\documentclass[aps,pra,onecolumn,11pt,tightenlines,notitlepage,nofootinbib,amsmath,amssymb]{revtex4-2}
\usepackage[T1]{fontenc}
\usepackage{lmodern}
\usepackage{graphicx}
\usepackage{microtype}
\usepackage{needspace}
\usepackage{xcolor}

\usepackage[normalem]{ulem}
\definecolor{crossref}{HTML}{184F6B}
\usepackage[unicode,colorlinks=true,linkcolor=crossref,urlcolor=crossref,
  citecolor=crossref,pdfauthor={},pdftitle={Squeezed-light-induced superconductivity}]{hyperref}
\makeatletter
\renewcommand{\section}{\@startsection{section}{1}{\z@}%
  {-2.1ex \@plus -.4ex \@minus -.1ex}{.9ex \@plus .1ex}{\normalfont\large\bfseries}}
\renewcommand{\subsection}{\@startsection{subsection}{2}{\z@}%
  {-1.8ex \@plus -.4ex \@minus -.1ex}{.65ex \@plus .1ex}{\normalfont\normalsize\bfseries}}
\def\@hangfroms@section#1#2{#1#2}
\def\@hangfrom@section#1#2#3{\@hangfrom{#1#2}#3}
\def\frontmatter@title@format{\Large\bfseries\centering\parskip\z@skip}
\makeatother
\newcounter{extendedfigure}
\newcommand{\mainlegend}[2]{%
  \par\smallskip\refstepcounter{figure}\label{#1}%
  \begin{minipage}{\linewidth}\small\leftskip=0pt\rightskip=0pt\parfillskip=0pt plus 1fil\noindent\textbf{Fig.~\thefigure\enspace\textbar\enspace}#2\end{minipage}}
\newcommand{\extendedlegend}[2]{%
  \par\smallskip\refstepcounter{extendedfigure}\label{#1}%
  \begin{minipage}{\linewidth}\small\leftskip=0pt\rightskip=0pt\parfillskip=0pt plus 1fil\noindent\textbf{Extended Data Fig.~\theextendedfigure\enspace\textbar\enspace}#2\end{minipage}}
\begin{document}

\title{Squeezed-light-induced superconductivity}
\author{Shohei Imai}
\email{imai@ap.t.u-tokyo.ac.jp}
\author{Kazuaki Takasan}
\email{takasan@ap.t.u-tokyo.ac.jp}
\affiliation{Department of Applied Physics, University of Tokyo,
Hongo, Tokyo 113-0033, Japan}
\date{\today}
\begin{abstract}
A central challenge in light-induced superconductivity is to promote Cooper pairing on ultrafast timescales with limited fluence. We show theoretically that field fluctuations and quantum coherence in bright squeezed vacuum (SV) can each enhance pairing in a normal metal. SV's broad amplitude distribution allows strong fields even at low mean intensity. In a two-dimensional model for $d$-wave superconductors, time-dependent mean-field calculations show that the pair amplitude can grow nearly exponentially under continuous-wave SV illumination but decay under conventional laser light of the same mean intensity. High-frequency Floquet theory predicts that this growth eventually occurs at any nonzero mean SV intensity. SV pulses require a lower mean fluence than laser pulses for the same amplification, and calculations with fast electronic relaxation suggest enhanced superconducting phase stiffness. To exploit SV's quantum coherence, we propose measuring the outgoing light and selecting an outcome that allows electronic states produced by different field amplitudes to interfere. Exact diagonalization on a finite lattice shows that SV can accelerate the growth of pair correlations beyond what is achievable with any classical light source at the same mean photon number and success probability. Our results open the way to ultrafast control of many-body order with quantum light.
\end{abstract}
\maketitle

Transient signatures of superconductivity have been reported well above the equilibrium transition temperature in several optically driven materials, including cuprates~\cite{Fausti2011,Hu2014} and the fulleride K$_3$C$_{60}$~\cite{Mitrano2016}. These observations have stimulated extensive experimental and theoretical studies of light-induced superconductivity~\cite{Zhang2020g,Ido2017,Dasari2018c,Chou2024}. One proposed approach uses Floquet engineering to narrow the electronic band through dynamical localization~\cite{Dunlap1986}, thereby increasing the strength of the attractive interaction relative to the bandwidth~\cite{Ido2017,Dasari2018c}. Pairing fluctuations take time to grow, yet intense irradiation can heat the system and nonequilibrium states undergo relaxation~\cite{Dasari2018c,Chou2024}. This raises the question of how to promote Cooper pairing with limited fluence and time.

Even at fixed mean fluence and pulse duration, one can vary the quantum state of the driving field. Conventional laser light is usually modeled as a coherent state (CS) with small relative photon-number fluctuations at high intensities. In bright squeezed vacuum (SV), the mean electric field vanishes despite the large mean photon number (\hyperref[sec:model]{Methods}). Field fluctuations are squeezed below the vacuum level at certain optical phases and amplified at others, potentially enhancing nonlinear optical processes~\cite{Spasibko2017a,Gorlach2023}. Recent experiments show that SV drives strong-field photoemission from metal tips~\cite{Heimerl2025} and that, at equal mean intensity, it generates high harmonics in solids more efficiently than conventional laser light does~\cite{Rasputnyi2024a}.

Can such fluctuations also promote the formation of many-body order in interacting electron systems? At the same mean photon number, SV has a broader distribution of driving amplitudes than a CS [Fig.~\ref{fig:1}a,b and Eq.~\eqref{eq:average}]. Even when the CS is too weak to induce a pairing instability, the tails of the SV distribution extend into a regime in which the Cooper pair amplitude grows exponentially. These rare strong fields could thus dominate the response over time. 
However, the phase of the pair amplitude depends on the drive strength, so even growing pair amplitudes can cancel one another upon averaging.

The quantum coherence of SV offers a further means of controlling pairing. In the external-field approximation, which neglects electronic backaction on the light, a classical mixture of coherent states with the same amplitude distribution as SV reproduces the average electronic response. In SV, however, these states form a quantum superposition. Measuring the outgoing light can then induce interference between the corresponding electronic states~\cite{Imai2026a}. A particular outcome signals that the desired electronic state has been prepared. This technique, known as heralding, is standard in quantum optics~\cite{Forbes2025,Velez2019}.

Here we show that SV's broad amplitude distribution can promote Cooper pairing at mean intensities below the threshold for conventional laser light. In a two-dimensional model for $d$-wave superconductors, exponential growth of the pair amplitude survives averaging over this distribution. By exploiting the quantum coherence of SV, we can also herald stronger pair correlations than any classical mixture can produce at the same mean photon number and success probability.

\section*{Cooper pairing below the laser-drive threshold}\label{sec:pair}
We first examine how optical amplitude statistics affect Cooper pairing in a normal metal.
With the cuprates in mind, we consider a two-dimensional square-lattice model of $d_{x^2-y^2}$-wave pairing with a mean-field transition temperature of 90~K~\cite{Keimer2015}.
We start from a normal metal at 300~K.
Light linearly polarized along a lattice diagonal couples to the nearest-neighbor hopping through the Peierls phase.
We compare CS and SV light in the same optical mode at equal mean photon number $\bar n$ (Fig.~\ref{fig:1}a,b).
Since the electric field has zero expectation value in SV, we introduce a common drive amplitude scale $A_0 \sim \sqrt{\bar n}$.
In the external-field approximation~\cite{Imai2026a}, the Peierls phase amplitude $A$ on each bond is fixed at $A_0$ for a CS, whereas for SV it follows a Gaussian distribution with zero mean and standard deviation $A_0$ (\hyperref[sec:model]{Methods}).

\begin{figure}[htbp]
\centering
\includegraphics[width=0.6\linewidth]{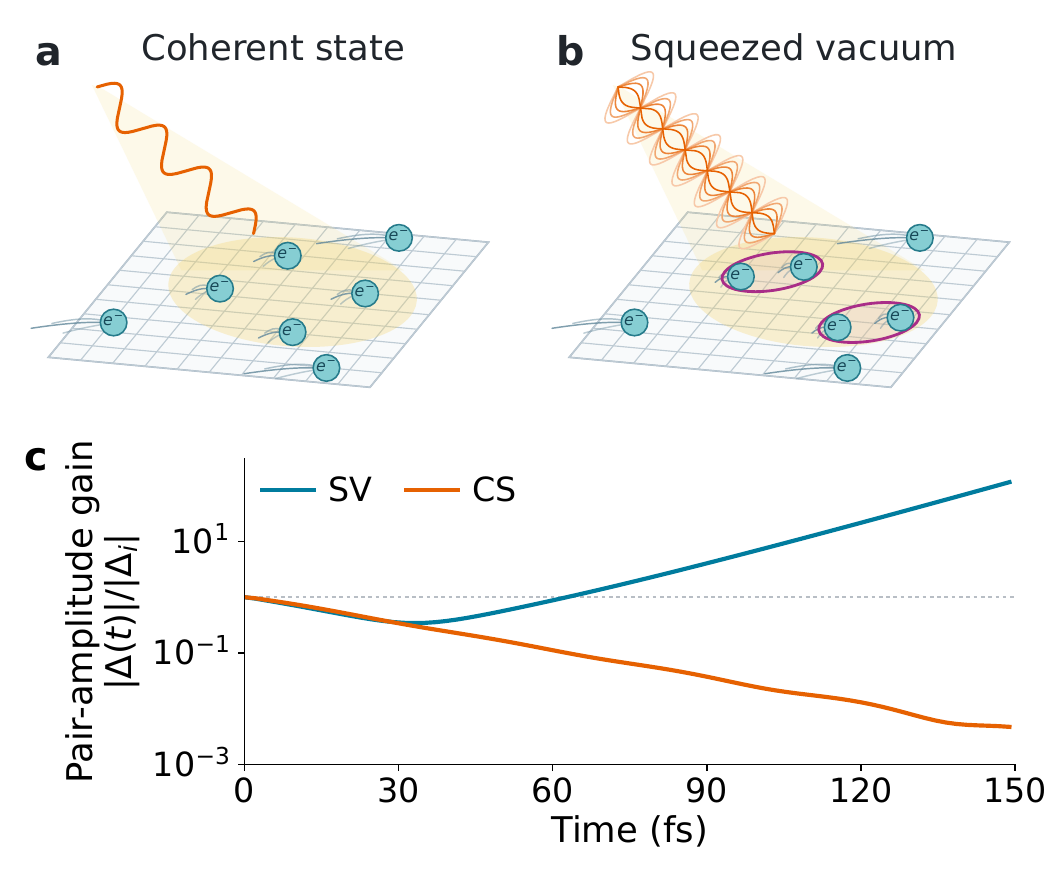}
\mainlegend{fig:1}{%
\textbf{Amplification of the pair amplitude by squeezed vacuum light.}
\textbf{a,b,} Schematic of matter driven by coherent-state (CS, \textbf{a}) and squeezed vacuum (SV, \textbf{b}) light with the same mean photon number.
SV can enhance the pair amplitude even when dynamical localization under CS driving is insufficient to induce a pairing instability.
The bundles of lines illustrate the broad amplitude distribution of SV. \textbf{c,} Time evolution of the pair-amplitude gain $|\Delta(t)|/|\Delta_i|$ under continuous driving by SV (blue) and a CS (orange).
We used time-dependent mean-field theory for $d$-wave pairing on a square lattice, with $A_0=0.85$, $\hbar\omega=2$~eV, $T_i=300$~K and an initial total pair field of $\delta=10^{-10}$~eV.
The SV gain is insensitive to a 100-fold increase in $\delta$ (Extended Data Fig.~\ref{ed:1}a).
}
\end{figure}

To identify a pairing instability, we examine whether a small pairing perturbation in the normal metal decays or grows under driving.
We prepare an initial pair amplitude $\Delta_i$ with a weak external pair source and remove the source as we turn on the light.
Without a pairing instability, the pair amplitude decays.
For each amplitude branch $A$, we solve the time-dependent Bardeen--Cooper--Schrieffer (BCS) equations self-consistently for the complex pair amplitude $\Delta_A(t)$~\cite{Tsuji2015a}.
With the outgoing light unmeasured, the pair amplitude for source $X=\mathrm{CS},\mathrm{SV}$ is given by
\begin{equation}\label{eq:average}
\begin{aligned}
\Delta_X(t) &= \int_{-\infty}^{\infty} dA\,P_X(A)\,\Delta_A(t), \\
P_{\mathrm{CS}}(A)&=\delta_{\mathrm{D}}(A-A_0),\quad
P_{\mathrm{SV}}(A)=\frac{e^{-A^2/(2A_0^2)}}{\sqrt{2\pi}A_0},
\end{aligned}
\end{equation}
where $P_X(A)$ is the amplitude distribution of the driving field.
A statistical mixture of classical fields with the same amplitude distribution reproduces Eq.~\eqref{eq:average}.
Thus, the unconditional pair amplitude does not reflect the nonclassicality of SV.
Even if it grows in some branches, phase differences can cause cancellation upon averaging over $A$.

Under SV driving, the Cooper pair amplitude turns from decay to growth, whereas it continues to decay under CS driving (Fig.~\ref{fig:1}c).
For $A_0=0.85$ and $\hbar\omega=2$~eV, the pair amplitude initially decays for both sources.
For SV, the pair amplitude starts increasing at about 33~fs, recovers its initial magnitude at about 63~fs and continues to grow nearly exponentially.
At $t \simeq 150$~fs, its magnitude has fallen to about 0.5\% of its initial value for a CS and risen to about 115 times its initial value for SV.
Thus, SV can induce a pairing instability at a fluence for which the pair amplitude decays under CS driving.

Optical amplitude statistics qualitatively change the boundary for pair amplification (Fig.~\ref{fig:2}a,b).
For a CS, amplification (red) occurs only above a finite threshold $A_0\simeq1.2$.
For SV, the amplification boundary shifts to smaller $A_0$ as the driving time increases.
At $t \simeq 150$~fs, amplification occurs even at $A_0=0.52$, corresponding to about one-fifth of the CS threshold intensity.

\begin{figure}[htbp]
\centering
\includegraphics[width=0.98\linewidth]{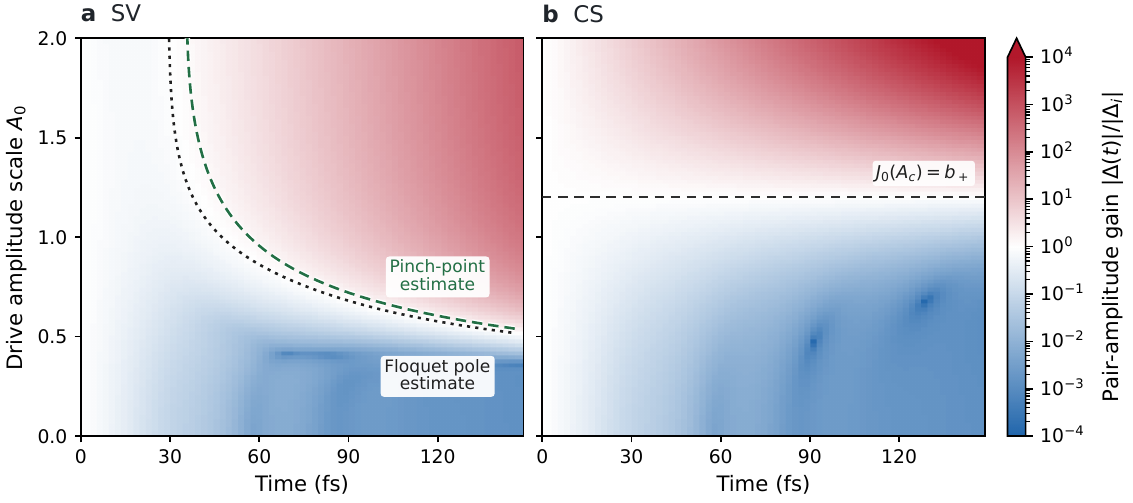}
\mainlegend{fig:2}{%
\textbf{Pair-amplitude gain and recovery times under continuous driving.} \textbf{a,b,} Pair-amplitude gain $|\Delta_X(t)|/|\Delta_i|$ as a function of time $t$ and drive amplitude scale $A_0$ for SV (\textbf{a}) and CS (\textbf{b}) driving.
White marks recovery of the initial magnitude, red amplification and blue decay.
The material parameters are as in Fig.~\ref{fig:1}.
In \textbf{a}, the black dotted and green dashed lines show recovery times estimated from the unstable Floquet poles and the pinch point in Eq.~\eqref{eq:asymptotic}, respectively (\hyperref[sec:poles]{Methods}).
In \textbf{b}, the black dashed line indicates the linear instability threshold $A_c\simeq1.203$ in the high-frequency limit.
}
\end{figure}

\section*{How amplitude averaging changes the instability}\label{sec:average}
We use high-frequency Floquet theory~\cite{Eckardt2015,Oka2019} to clarify the nature of the SV-induced pairing instability.
With increasing photon energy, the SV-driven dynamics in Fig.~\ref{fig:1}c approach the high-frequency limit (Extended Data Fig.~\ref{ed:1}b).
To lowest order in the high-frequency expansion, averaging the Peierls phase factor over one optical cycle at fixed $A$ renormalizes the nearest-neighbor hopping from $t_h$ to $t_h J_0(A) \equiv t_h b_A$~\cite{Dunlap1986}.
Here, $J_0$ is the zeroth-order Bessel function of the first kind.
For nonzero $A$, $|J_0(A)|<1$, so that dynamical localization narrows the band.
Since the attraction $V_d$ remains unchanged, its strength relative to the bandwidth increases.

The poles of the branch-resolved pair susceptibility $\chi_A(z)$ determine when this effect leads to exponential growth of the pair amplitude.
For a time dependence $e^{-izt/\hbar}$, a collective pole $z_p(A)$ in the upper half of the complex energy plane gives an exponentially growing pair mode~\cite{Barankov2006,Dehghani2017}.
For a CS, a collective pole enters the upper half-plane when the bandwidth reduction factor $J_0(A_0)$ falls below $b_+\simeq0.6695$ (\hyperref[sec:poles]{Methods}).
The resulting threshold $A_c\simeq1.203$ agrees well with the nearly horizontal boundary (white) in Fig.~\ref{fig:2}b.
Can stronger dynamical localization explain amplification at low SV intensities?
Averaging the effective hopping over the SV amplitude distribution predicts a threshold of about 1.344, even higher than for a CS and inconsistent with Fig.~\ref{fig:2}a.

The key to the SV-induced pairing instability is that amplitude averaging changes the singularity structure of the pair susceptibility.
Averaging the self-consistent branch responses gives
\begin{equation}\label{eq:susceptibility}
\chi_{\mathrm{SV}}(z)=\int dA\,P_{\mathrm{SV}}(A)\chi_A(z).
\end{equation}
Since the collective pole $z_p(A)$ depends on $A$, even exponentially growing modes are subject to phase cancellation upon averaging.
An exponentially growing contribution survives, however, if $z_p(A)$ has a complex stationary point $A_s$ and the two corresponding singularities pinch the integration contour in the complex $A$ plane~\cite{Huerre1990}.
The pole position varies quadratically in $A-A_s$ near the stationary point.
The averaged susceptibility thus develops a branch-point singularity of the form $(z-z_p(A_s))^{-1/2}$ (a pinch singularity).
In our model, we find a branch point at $z_p(A_s)=(103.53+42.01i)\,\mathrm{meV}$ for amplitude up to the first zero of $J_0$ ($|A|<2.405$) (\hyperref[sec:poles]{Methods}).
The corresponding pair amplitude has the long-time asymptotic form
\begin{equation}\label{eq:asymptotic}
\frac{\Delta_{\mathrm{SV}}^{(s)}(t)}{\Delta_i}
\propto A_0^{-1}e^{-A_s^2/2A_0^2} \, t^{-1/2}e^{-iz_p(A_s)t/\hbar}.
\end{equation}
This branch point satisfies $\operatorname{Im}z_p(A_s)>0$ and has nonzero weight for any $A_0>0$.
Thus, within linearized Floquet theory for continuous-wave driving, the SV-induced pairing instability has no finite drive threshold.

The mean SV intensity controls when amplification becomes apparent.
The equations determining the branch point are independent of the distribution width $A_0$.
The exponential growth rate $\operatorname{Im}z_p(A_s)/\hbar$ is therefore independent of intensity.
By contrast, the weight of the growing contribution in Eq.~\eqref{eq:asymptotic} becomes exponentially small for weak driving and cannot be captured by a perturbative expansion in $A_0$.
The weaker the light, the longer it takes for exponential growth to offset this small weight and restore the initial magnitude.
The recovery time estimated from Eq.~\eqref{eq:asymptotic}  captures the shift of the amplification boundary towards smaller $A_0$ at later times (green dashed line in Fig.~\ref{fig:2}a).
For a quantitative estimate, we determine the complex amplitude of each unstable mode from the initial state and integrate its time evolution over the optical amplitude (black dotted line).
Without fitting, this procedure reproduces the recovery time from carrier-resolved real-time calculations to within 3~fs.

\section*{Pulsed pairing and signatures of phase stiffness}\label{sec:pulse}
Since amplification takes time under weak SV driving, we examine whether SV can reduce the fluence required for a pairing instability even under pulsed driving.
We use pulses with a photon energy of 2~eV and an intensity full width at half maximum of 100~fs.
The driving intensity experienced by a pairing fluctuation and the time available for its amplification depend on when it occurs.
To identify amplified fluctuations, we vary the impulse time $s$ of a weak pair source with fixed time integral.
A brief transient occurs even without light, so we normalize each response to its first peak (\hyperref[sec:impulses]{Methods}).

For SV at $A_0=0.85$, the optimal impulse time is $s=-65.8$ fs, and the gain reaches 5.81 at $t=65.8$ fs.
At the same $s$ and $t$, the gain is below 0.01 for a CS and for no illumination (Extended Data Fig.~\ref{ed:2}).
With $s$ optimized separately for each source and $A_0$, the lowest sampled $A_0$ giving at least fivefold gain in the second half of the pulse is 0.85 for SV and 1.50 for a CS (Fig.~\ref{fig:3}a,b).
Mean fluence scales as $A_0^2$, so SV requires about one-third as much.

\begin{figure}[thbp]
\centering
\includegraphics[width=0.9\linewidth]{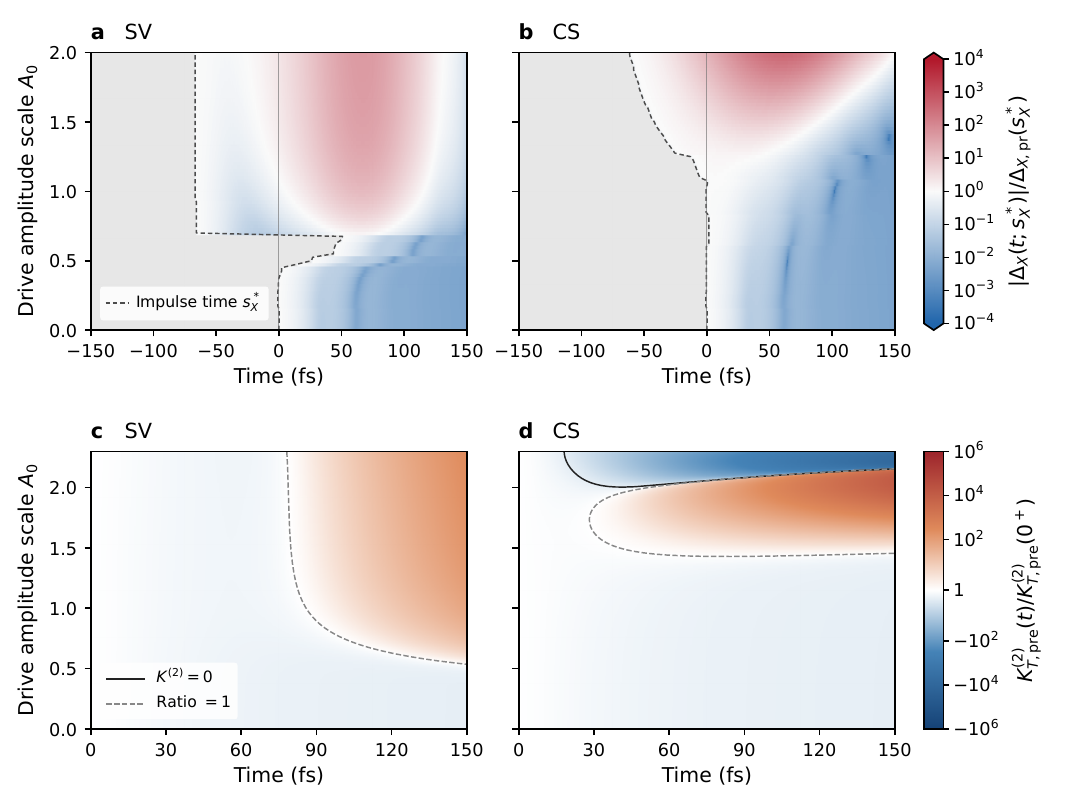}
\mainlegend{fig:3}{%
\textbf{Pair amplification under pulsed driving and enhanced transverse electromagnetic response after a Floquet quench.}
\textbf{a,b,} Pair-amplitude gain $|\Delta_X(t;s_X^*)|/\Delta_{X,\mathrm{pr}}(s_X^*)$ as a function of time $t$ and drive amplitude scale $A_0$ for pulsed SV (\textbf{a}) and CS (\textbf{b}) driving.
We solve the collisionless time-dependent BCS equations self-consistently for 2~eV pulses with an intensity full width at half maximum of 100~fs, centered at $t=0$.
The dashed line marks the optimal impulse time $s_X^*(A_0)$ of the weak pair source, chosen to maximize $|\Delta_X|$ in the second half of the pulse.
The gain is normalized to the first peak of $|\Delta_X|$ just after the impulse and displayed on a logarithmic scale.
\textbf{c,d,} Transverse response after a high-frequency quench for SV (\textbf{c}) and a CS (\textbf{d}).
We included Bhatnagar--Gross--Krook (BGK) relaxation at fixed mean particle number, with effective hopping $t_hJ_0(A)$, bath temperature 300~K and relaxation time $\tau=50$~fs.
With a static transverse probe present from the outset, we extracted the coefficient $K_{T,\mathrm{pre},X}^{(2)}$ of $\delta^2$ in the transverse response kernel.
Color shows $R_X=K_{T,\mathrm{pre},X}^{(2)}(t)/K_{T,\mathrm{pre},X}^{(2)}(0^+)$ on an $\operatorname{asinh}(R_X-1)$ scale, where $0^+$ denotes the instant immediately after the quench.
White and the gray dashed line indicate $R_X=1$, and the solid black line indicates $K_{T,\mathrm{pre},X}^{(2)}=0$.
The material parameters are as in Fig.~\ref{fig:1}.
}
\end{figure}

Out of equilibrium, growth of the pair amplitude does not guarantee the emergence of magnetic screening, which reflects phase stiffness~\cite{Wang2021k,Fava2024a,Michael2026}.
To probe phase stiffness, we return to the high-frequency limit of continuous-wave driving and apply a static transverse probe starting before irradiation.
The induced current gives the long-wavelength transverse response kernel $K_{T,\mathrm{pre}}$.
We quantify the change from the normal state by the coefficient $K_{T,\mathrm{pre}}^{(2)}$ of $\delta^2$, where $\delta$ is the initial total pair field (\hyperref[sec:relaxation]{Methods}).
In equilibrium, this static transverse response gives the Meissner kernel~\cite{Scalapino1993}.
Under driving, a positive $K_{T,\mathrm{pre}}^{(2)}$ contributes to magnetic screening for this probe history.

Without relaxation, the transverse response kernel decreases as the pair amplitude grows, both for a CS and for each SV branch.
Our model gives $K_{T,\mathrm{pre},A}(t)-K_{T,\mathrm{pre},A}(0^+)=-(|\Delta_A(t)|^2-|\Delta_i|^2)/(2V_d)$ (\hyperref[sec:relaxation]{Methods}).
For nearest-neighbor hopping, the diamagnetic term is proportional to the negative of the kinetic energy~\cite{Seibold2022}.
As pairing lowers the interaction energy, the kinetic energy must rise by energy conservation, reducing the diamagnetic term.
The probe-induced paramagnetic current depends on the occupation difference between the states $(\boldsymbol{k},\uparrow)$ and $(-\boldsymbol{k},\downarrow)$, which have opposite velocities.
Pair creation and annihilation change both occupations equally, leaving the long-wavelength paramagnetic term constant.
By contrast, quasiparticle momentum relaxation during the cooling of photoexcited superconductors is known to reduce the paramagnetic term and increase the net current~\cite{Yang2026a}.

We model relaxation through energy exchange with a 300~K bath at fixed mean particle number (\hyperref[sec:relaxation]{Methods}).
The occupation difference responsible for the paramagnetic current can then change as pairing develops.
For SV driving at $A_0=0.85$ and a relaxation time of $\tau=50$~fs, pairing reduces the paramagnetic term more than the diamagnetic term.
After 150~fs, $K_{T,\mathrm{pre}}^{(2)}$ reaches 34.3 times its initial postquench value for SV but falls to 0.058 times its corresponding value for a CS (Fig.~\ref{fig:3}c,d).
With sufficiently fast relaxation, the electronic distribution can track the thermal distribution of the instantaneous Floquet effective Hamiltonian determined by the evolving pair field.
This may restore the link between pair amplitude and phase stiffness familiar from equilibrium superconductivity.

\section*{Heralded nonclassical acceleration of pairing}\label{sec:herald}
The unconditional SV responses discussed so far can all be reproduced by a coherent-state mixture with the same amplitude distribution.
However, interbranch coherence in SV can generate quantum correlations between the optical and pair amplitudes during amplification.
We therefore ask whether measuring the outgoing light can herald nonclassical enhancement of Cooper pairing.

Electronic fluctuations within each amplitude branch constrain nonclassical enhancement achievable by heralding.
Let $O_A$ be the expectation value of an electronic observable $\hat O$ in branch $A$ and $O_E$ its expectation value conditioned on an optical measurement outcome of probability $p$.
In general, we have (\hyperref[sec:bound]{Methods})
\begin{equation}\label{eq:variance}
O_E\leq\max_A O_A+
\sqrt{\frac{1-p}{p}\int dA\,P_{\mathrm{SV}}(A)
\operatorname{Var}_A(\hat O)}.
\end{equation}
For the BCS product states considered above, both quadratures of the pair amplitude per site are self-averaging, with variance $\mathcal{O}(N^{-1})$.
At fixed success probability, the excess over $\max_A O_A$ is thus at most $\mathcal{O}(N^{-1/2})$.
We therefore turn to the collective pairing operator $\hat B_d/\sqrt N$, whose fluctuations remain finite even in the normal state.
Without an external pair source, normal-state mean-field theory cannot describe their growth through pair scattering.
We therefore use exact diagonalization (ED) of the original reduced $d$-wave BCS model on a finite lattice to follow the growth of the pair correlation $Q=\langle\hat B_d^\dagger\hat B_d\rangle/N$ while preserving particle-number symmetry.

We compare SV and classical light by matching the optical mode, waveform, polarization, mean photon number and success probability.
For classical light, we allow arbitrary mixtures of coherent states~\cite{Sudarshan1963,Glauber1963a} and postselection with exact knowledge of the drive amplitude in each trial.
The postselected pair correlation is a convex combination of the branch values $Q_A(t)$ and cannot exceed their maximum.
Under our conditions, this maximum is attainable by accepting only trials with the optimal drive amplitude and adjusting the amplitude of the rejected trials to match the mean photon number.
Thus, $Q_{\mathrm{cl,max}}(t)=\max_A Q_A(t)$ (\hyperref[sec:bound]{Methods}).
For SV, a measurement of the outgoing light can instead induce interference between probability amplitudes from different branches.
This requires the positive operator $E$ associated with the selected outcome to have off-diagonal elements in the amplitude basis.
We define the nonclassicality witness $W_Q=Q_E/Q_{\mathrm{cl,max}}$.
A value $W_Q>1$ certifies that no classical mixture with postselection can reproduce the heralded pair correlation under the same constraints.

Figure 4a shows the evolution of $Q$ following a high-frequency Floquet quench on a 20-site square lattice ($n=0.85$, $T_i=300$~K).
For $A_0=0.85$ and $p=1\%$, we optimize the optical measurement for SV and the classical drive amplitude independently at each observation time.
At $t=12$~fs, the unconditional SV pair correlation is 0.101 and the classical bound is 0.326.
Successful heralding with SV gives 0.482, or 1.48 times this bound.
Heralded SV reaches a given level of pair correlation sooner than any classical drive can under the same constraints.
The witness $W_Q$ reaches its maximum of 2.72 at $t=3.3$~fs and then gradually decreases (Fig.~\ref{fig:4}b).

To understand this acceleration, we represent electron and hole pairs by one collective bosonic mode each.
In the low-excitation approximation, this effective model with equal mode weights qualitatively reproduces the early peak and subsequent decrease in $W_Q$ (Fig.~\ref{fig:4}b).
The collective coordinates $X_+,P_-$ corresponding to the real and imaginary parts of the pair amplitude commute.
With $r^2=X_+^2+P_-^2$, the pair correlation is $Q \propto \langle r^2\rangle$ (\hyperref[sec:collective]{Methods}).
In each branch, the matter state is a two-mode squeezed vacuum with wave function $\psi_A(r) \propto e^{-\zeta_A r^2/2}$.
The growth of $Q_A\propto1/\operatorname{Re}\zeta_A$ thus appears as a broadening of a Gaussian centered at the origin (blue line in Fig.~\ref{fig:4}c).
The probability density peaks at the origin for any classical mixture.
We consider an optical measurement that coherently superposes two nearby states with different pairing rates.
Adjusting their complex weights to cancel the wave function at the origin, we obtain
\begin{equation}\label{eq:interference}
\psi_E(r)\propto
e^{-\zeta r^2/2}-e^{-(\zeta+\delta\zeta)r^2/2}
\simeq\frac{\delta\zeta}{2}r^2e^{-\zeta r^2/2}.
\end{equation}
Destructive interference suppresses contributions at small pair amplitudes.
After normalization, the pair correlation approaches three times that of either branch.
Consistent with this interference mechanism, the optimal measurement at 12~fs heralds a state with a ring-shaped distribution peaking at $r=2.98$ and a density at the origin suppressed to 1.7\% of the maximum (red line in Fig.~\ref{fig:4}c).

The nonclassical enhancement in Fig.~\ref{fig:4} requires superposing amplitude branches while controlling their relative phases.
Such superpositions can be realized by measuring the quadrature conjugate to the drive amplitude~\cite{Imai2026a} or by reversing the squeezing of the incident SV through inverse optical parametric amplification~\cite{Manceau2017} followed by photon-number detection.
Each branch acquires an amplitude-dependent phase $-\langle\hat T\rangle_i J_0(A)t/\hbar$ arising from the initial mean electronic kinetic energy $\langle\hat T\rangle_i$.
A quadratic phase gate~\cite{Miwa2009} or the Kerr nonlinearity recently demonstrated for SV~\cite{Rasputnyi2026} could help compensate for this nonlinear phase.
A common correction, however, cannot remove interbranch phase differences that vary among thermally occupied electronic states.
How much of the nonclassical enhancement survives in larger systems therefore remains open.

\Needspace{17\baselineskip}
\begin{figure}[thbp]
\centering
\includegraphics[width=1\linewidth]{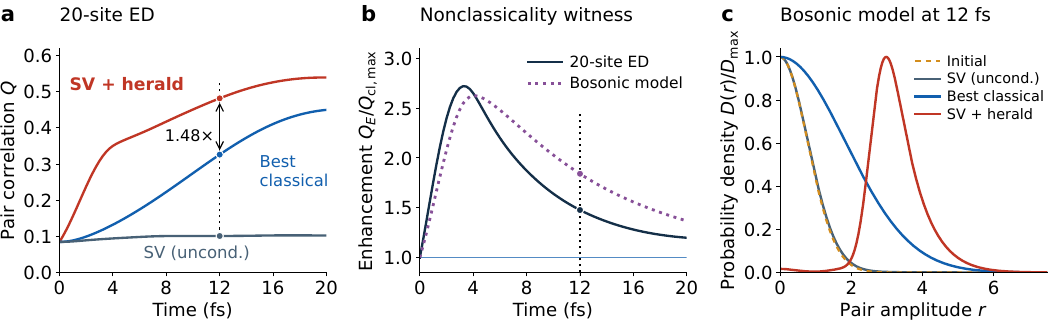}
\mainlegend{fig:4}{%
\textbf{Acceleration of Cooper pairing beyond the classical bound by measuring the outgoing light.}
\textbf{a,} Pair correlation $Q=\langle\hat B_d^\dagger\hat B_d\rangle/N$ obtained by exact diagonalization (ED) of the reduced $d$-wave BCS model with 17 electrons on 20 sites.
Starting from canonical thermal equilibrium at 300~K, we quenched the system to the high-frequency effective Hamiltonian at $t=0$.
Red, blue and gray lines show the heralded SV pair correlation, the classical bound and the unconditional SV pair correlation, respectively.
The optical measurement and the classical drive amplitude were optimized independently at each observation time.
We set $A_0=0.85$ and matched the success probability at $p=1\%$ for the conditional comparison.
\textbf{b,} Nonclassicality witness $W_Q=Q_E/Q_{\mathrm{cl,max}}$ for ED (solid) and the symmetric two-mode boson model (dotted). $W_Q>1$ witnesses nonclassicality.
\textbf{c,} Joint probability density $D(r)$ of the collective coordinates $X_+,P_-$ in the two-mode boson model as a function of distance $r=\sqrt{X_+^2+P_-^2}$ from the origin.
}
\end{figure}

\section*{Experimental prospects and outlook}\label{sec:outlook}
A practical challenge in light-induced superconductivity is to amplify Cooper pairing without damaging the material.
Using the lattice and optical constants of YBCO as a reference~\cite{Beno1987,Rosenberg1990}, we estimate that a tenfold increase in the pair amplitude after 150~fs of continuous driving at a photon energy of 2~eV requires a mean incident fluence of 4.0~J\,cm$^{-2}$ for a CS and 0.84~J\,cm$^{-2}$ for SV (Fig.~\ref{fig:2}).
For 100~fs pulses, a fivefold increase requires 3.4~J\,cm$^{-2}$ for a CS and 1.1~J\,cm$^{-2}$ for SV (Fig.~\ref{fig:3}).
SV thus reduces the required mean fluence by a factor of three to five, bringing it close to the ablation threshold of 0.8~J\,cm$^{-2}$ reported for YBCO thin films under femtosecond laser irradiation~\cite{Umenne2017}.
Encouragingly, recent experiments on high-harmonic generation in solids have shown that SV can access peak intensities well beyond the damage threshold for coherent light, owing to the temporal sparsity of intense pulses~\cite{Rasputnyi2024a}.
Whether a similar advantage extends to light-induced superconductivity remains an open experimental question.

Our external-field approximation for quantum light preserves the superposition of branches during electronic evolution but neglects how absorption and emission by electrons modify the driving field and thereby affect pairing.
If the driving waveform changes little during observation, we expect the thresholdless pairing instability arising from the broad amplitude distribution to persist.
In measurements of the outgoing light, however, even small changes to the driving field can weaken interbranch interference if unobserved optical modes retain information distinguishing the branches~\cite{Zurek2003}.
Reassessing the classical bound in the presence of electronic backaction would help determine how much quantum acceleration survives at fixed success probability.

\clearpage
\section*{Methods}\label{sec:methods}
\subsection*{Model and time-dependent mean-field dynamics}\label{sec:model}
We consider a reduced BCS model~\cite{Bardeen1957} describing the scattering of spin-singlet pairs with zero center-of-mass momentum on an $N$-site square lattice.
Setting the lattice constant to unity, we write the electronic Hamiltonian in the interaction picture with respect to the free photon Hamiltonian as
\begin{equation}\label{eq:hamiltonian}
\begin{aligned}
\hat H(t)&=\sum_{\boldsymbol{k},\sigma}
[\epsilon_{\boldsymbol{k}-\hat{\boldsymbol{\mathcal{A}}}(t)}-\mu_i]
\hat n_{\boldsymbol{k}\sigma}
-\frac{V_d}{N}\hat B_d^\dagger\hat B_d,\\
\hat B_d&=\sum_{\boldsymbol{k}}\phi_{\boldsymbol{k}}
\hat c_{-\boldsymbol{k}\downarrow}\hat c_{\boldsymbol{k}\uparrow},\qquad
\phi_{\boldsymbol{k}}=\frac{\cos k_x-\cos k_y}{2}.
\end{aligned}
\end{equation}
The nearest-neighbor dispersion is $\epsilon_{\boldsymbol{k}}=-2t_h(\cos k_x+\cos k_y)$.
We held the attraction $V_d>0$ fixed throughout driving.
A single propagating mode $\hat a$, uniform across the sample and polarized along a lattice diagonal, gives dimensionless bond Peierls phases $\hat{\mathcal{A}}_x=\hat{\mathcal{A}}_y=gf(t)(\hat a e^{-i\omega t}+\hat a^\dagger e^{i\omega t})$.
Here, $f(t)$ is the vector potential envelope and $g$ the vacuum standard deviation of the Peierls phase at the envelope maximum.
For continuous driving, we switched on the light at $t=0$ with $f(t)=1$ thereafter.

We assume initially uncorrelated electrons and light and neglect electronic backaction on the light within the external-field approximation~\cite{Imai2026,Imai2026b,Imai2026a}.
We take the weak-coupling limit $g\to0$, $\bar{n}\to\infty$ at fixed drive amplitude scale $A_0=2g\sqrt{\bar{n}}$.
A CS of real amplitude $\alpha$ gives a definite Peierls phase amplitude $A=2g\alpha$.
For SV $\exp[r(\hat a^{\dagger 2}-\hat a^2)/2]|0\rangle$ with squeezing parameter $r$, $\langle \hat a\rangle=0$ but $\bar{n}=\sinh^2r$ implies $A_0 \to ge^r$.
We express SV as a superposition of coherent states with real amplitudes~\cite{Janszky1990}.
The overlap between the CSs in branches $A$ and $A'$ is $\exp[-(A-A')^2/(8g^2)]$, which vanishes for $A \neq A'$ in this limit.
Tracing out light gives a mixture of electronic states $\rho_A(t)$ driven by the bond phase $\mathcal{A}_A(t)=Af(t)\cos\omega t$,
\begin{equation}\label{eq:distribution}
\rho_X(t)=\int_{-\infty}^{\infty} dA\,P_X(A)\rho_A(t).
\end{equation}
Each branch has constant $A$, and $\langle A^2\rangle_X=A_0^2$ for both sources.

For $t_h=0.25$~eV and electron density $n=0.85$, the linearized gap equation gives $V_d=0.6396826754$~eV for an undriven mean-field transition temperature of 90~K.
At $T_i=300$~K the normal-state number equation gives $\mu_i=-0.0782208852$~eV.
In branch $A$, we define $\kappa_{A\boldsymbol{k}}=\operatorname{Tr}\!\left(\rho_A\hat c_{-\boldsymbol{k}\downarrow}\hat c_{\boldsymbol{k}\uparrow}\right)$, $d_{A\boldsymbol{k}}=1-\operatorname{Tr}\!\left[\rho_A(\hat n_{\boldsymbol{k}\uparrow}+\hat n_{-\boldsymbol{k}\downarrow})\right]$ and the internal pair field $\Delta_A=(V_d/N)\sum_{\boldsymbol{k}}\phi_{\boldsymbol{k}}\kappa_{A\boldsymbol{k}}$.
Without a source, the normal-state mean-field solution remains at $\Delta_A=0$.
For continuous driving, we therefore used an external pair source $-\eta_i\hat B_d^\dagger-\eta_i^*\hat B_d$ to prepare a thermal equilibrium state with a prescribed real initial total pair field $\delta=\Delta_i+\eta_i$.
We kept $\mu_i$ at its normal-state value.
With $\xi_{\boldsymbol{k}}=\epsilon_{\boldsymbol{k}}-\mu_i$ and $E_{\boldsymbol{k}}=\sqrt{\xi_{\boldsymbol{k}}^2+\delta^2\phi_{\boldsymbol{k}}^2}$, all branches initially satisfy
\begin{equation}\label{eq:initial}
\bigl(\kappa_{A\boldsymbol{k}}(0),d_{A\boldsymbol{k}}(0)\bigr)
=\frac{\tanh[E_{\boldsymbol{k}}/(2k_{\mathrm{B}}T_i)]}{E_{\boldsymbol{k}}}
\left(\frac{\delta\phi_{\boldsymbol{k}}}{2},\xi_{\boldsymbol{k}}\right).
\end{equation}
For $\delta=10^{-10}$~eV, we normalized the gain to the initial internal pair field $\Delta_i=6.69458\times10^{-11}$~eV.
For pulses, we started from the normal state ($\delta=0$) and applied a weak pair impulse at $s$ (see below).

After source removal, we applied the time-dependent mean-field approximation~\cite{Tsuji2015a} to pairing in each branch.
Averaging the single-particle energies of paired states $\boldsymbol{k}\uparrow$ and $-\boldsymbol{k}\downarrow$ gives $\xi^+_{A\boldsymbol{k}}(t)=\epsilon_{\boldsymbol{k}}\cos[\mathcal{A}_A(t)]-\mu_i$.
The collisionless equations read
\begin{equation}\label{eq:motion}
\begin{aligned}
i\hbar\dot{\kappa}_{A\boldsymbol{k}}
&=2\xi^+_{A\boldsymbol{k}}(t)\kappa_{A\boldsymbol{k}}
-\phi_{\boldsymbol{k}}\Delta_A d_{A\boldsymbol{k}},\\
\hbar\dot{d}_{A\boldsymbol{k}}
&=-4\phi_{\boldsymbol{k}}\operatorname{Im}(\Delta_A^*\kappa_{A\boldsymbol{k}}).
\end{aligned}
\end{equation}
For Figs.~\ref{fig:1} and~\ref{fig:2}, we used a $256\times256$ midpoint momentum grid and 288 time steps per optical cycle ($\hbar\omega=2$~eV), updating the carrier and $\Delta_A$ at each fourth-order Runge--Kutta stage.
We integrated over $A$ using 16-point Gauss--Legendre quadrature per interval, splitting $[0,7]$ into 9 intervals for Fig.~\ref{fig:1} and $[0,16]$ into 24 for Fig.~\ref{fig:2}.
Independent tests with a finer grid ($384\times384$) or 24 points per interval gave maximum relative gain changes below $10^{-5}$ at the points in Fig.~\ref{fig:1}.
At $A_0=0.85$, increasing $\delta$ to $10^{-8}$~eV changed the SV gain at 148.9~fs by only $1.3\times10^{-5}$ in relative terms (Extended Data Fig.~\ref{ed:1}a).

\subsection*{Floquet poles}\label{sec:poles}
To identify normal-state instability, we linearize the high-frequency limit of Eq.~\eqref{eq:motion} in the initial pair field $\delta$.
For continuous-wave driving in this limit, we remove the source at $t=0$ and switch $\xi^+_{A\boldsymbol{k}}(t)$ to $b_A\epsilon_{\boldsymbol{k}}-\mu_i$ ($b_A=J_0(A)$).
Extended Data Fig.~\ref{ed:1}b confirms convergence of the carrier-resolved gain to this quench result for the initial state and amplitude distribution of Fig.~\ref{fig:1}c.
To first order about the normal state, the occupation factor remains fixed, $d_{A\boldsymbol{k}}(t)=d_{\boldsymbol{k}}(0)+\mathcal{O}(\delta^2)$.
The response of $\langle\hat B_d\rangle/N$ to the external pair source is
\begin{equation}\label{eq:response}
\begin{aligned}
\chi_{0,A}(z)&=\frac{1}{N}\sum_{\boldsymbol{k}}
\frac{\phi_{\boldsymbol{k}}^2 d_{\boldsymbol{k}}(0)}
{2(b_A\epsilon_{\boldsymbol{k}}-\mu_i)-z},\\
D(A,z)&=1-V_d\chi_{0,A}(z),\qquad
\chi_A(z)=\frac{\chi_{0,A}(z)}{D(A,z)}.
\end{aligned}
\end{equation}
Here, $\chi_{0,A}$ is the bare pair susceptibility and $D(A,z_p)=0$ determines the collective poles~\cite{Barankov2006}.

As the CS amplitude increases from zero, a collective pole enters the upper half-plane from the two-particle continuum.
At the threshold, the pole condition requires $\operatorname{Im}\chi_{0,A_c}(z_c+i0^+)=0$.
Within the continuum, this condition is met when the resonant states lie on the initial Fermi surface $\epsilon_{\boldsymbol{k}}=\mu_i$, where $d_{\boldsymbol{k}}(0)$ changes sign.
The threshold pole energy is thus $z_c=2(b_+-1)\mu_i$.
Each denominator in $\chi_{0,A_c}$ reduces to $2b_+\xi_{\boldsymbol{k}}$, so $D(A_c,z_c+i0^+)=0$ gives
\begin{equation}\label{eq:threshold}
J_0(A_c)=b_+
=\frac{V_d}{N}\sum_{\boldsymbol{k}}
\frac{\phi_{\boldsymbol{k}}^2d_{\boldsymbol{k}}(0)}{2\xi_{\boldsymbol{k}}}
=\lim_{\delta\to0}\frac{\Delta_i}{\delta}
=0.669458.
\end{equation}
The smallest positive root is $A_c=1.20336$ (Fig.~\ref{fig:2}b).
For comparison, averaging the effective hopping first would predict an SV threshold $A_0=1.34409$, given by $\int dA\,P_{\mathrm{SV}}(A)J_0(A)=e^{-A_0^2/4}I_0(A_0^2/4)=b_+$, where $I_0$ is the zeroth-order modified Bessel function of the first kind.

To obtain complex mode amplitudes after source removal, we Laplace-transformed the linearized equations with the initial conditions in Eq.~\eqref{eq:initial}.
For sufficiently large $\operatorname{Im}z$, we obtain
\begin{equation}\label{eq:transform}
\begin{aligned}
R(A,z)&=\frac{1}{i\hbar}\int_0^\infty dt\,e^{izt/\hbar}
\frac{\Delta_A(t)}{\Delta_i}\\
&=\frac{V_d}{N\Delta_i D(A,z)}
\sum_{\boldsymbol{k}}
\frac{\phi_{\boldsymbol{k}}\kappa_{A\boldsymbol{k}}(0)}
{z-2(b_A\epsilon_{\boldsymbol{k}}-\mu_i)}.
\end{aligned}
\end{equation}
At a simple upper-half-plane pole $z_p(A)$, the residue $\mathcal Z(A)$ follows by replacing $D(A,z)$ with $\partial_zD(A,z)$ in Eq.~\eqref{eq:transform} and setting $z=z_p(A)$.
Let $\mathcal U_+$ denote the positive real amplitudes with an unstable pole.
The black dotted line in Fig.~\ref{fig:2}a marks the first time
\begin{equation}\label{eq:modes}
G_{\mathrm{pole}}(t)=2\left|\int_{\mathcal U_+}dA\,
P_{\mathrm{SV}}(A)\mathcal Z(A)e^{-iz_p(A)t/\hbar}\right|
\end{equation}
reaches unity from below.
The factor of two accounts for negative amplitudes.

For SV, we analytically continued $z_p(A)$ from positive real amplitudes up to the first zero of $J_0$ into the complex $A$ plane.
Solving $D(A_s,z_s)=\partial_A D(A_s,z_s)=0$ gave $A_s=2.19833-0.17323i$ and $z_s=z_p(A_s)=(103.53+42.01i)\,\mathrm{meV}$.
To verify the pinch~\cite{Huerre1990}, we set $z=z_s+i\eta$ and tracked two roots of $D(A,z)=0$ initially lying on opposite sides of the real $A$ axis as we decreased $\eta$ from 10~meV to zero.
When the upper root crossed the real axis at $\eta=6.683$~meV, we deformed the contour downwards.
The roots coalesced at $A_s$ from opposite sides of the contour.
We checked the contour integral of $P_{\mathrm{SV}}R$ against the residue-corrected real-axis integral.

Expanding $D$ near coalescence gives
\begin{equation}\label{eq:pinch}
\begin{aligned}
D(A,z)&\simeq
\left.\partial_zD\right|_{(A_s,z_s)}
\left[z-z_s-\tfrac12 z_p''(A_s)(A-A_s)^2\right],\\
z_p''(A_s)&=-\left.\frac{\partial_A^2D}{\partial_zD}\right|_{(A_s,z_s)}
=(-0.3470-0.1714i)\,\mathrm{eV}.
\end{aligned}
\end{equation}
The amplitude integral of $1/D$ thus develops a $(z-z_s)^{-1/2}$ singularity.
After amplitude averaging and inverse Laplace transformation of $R$, the combined contribution from $\pm A_s$ has the long-time asymptotic form
\begin{equation}\label{eq:prefactor}
\frac{\Delta_{\mathrm{SV}}^{(s)}(t)}{\Delta_i}
\sim\frac{2\mathcal Z(A_s)}{A_0}
\sqrt{\frac{\hbar}{i t\,z_p''(A_s)}}
\exp\!\left[-\frac{A_s^2}{2A_0^2}-\frac{iz_st}{\hbar}\right].
\end{equation}
We chose the square root with positive real part.
Here, $\mathcal Z(A_s)=0.83871+0.14284i$ and $\operatorname{Re}(A_s^2)/2=2.40133$.
The green dashed line in Fig.~\ref{fig:2}a marks when the modulus on the right reaches unity from below.

For the poles, we replaced momentum sums by integrals over the $\phi_{\boldsymbol{k}}^2$-weighted density of states.
We split the integral at $\epsilon=\mu_i,0$ and used 600-point Gauss--Legendre quadrature in $\sqrt{|\epsilon|}$ per interval.
For poles near the real axis, we subtracted the local linear expansion of the spectral density and added back its integral analytically.
In each of three unstable intervals in $0<A\le16$, we used 400 points and locally integrated in the square root of the distance from endpoints where the residue diverges.
At $A_0=0.85$, we sampled 0--150~fs every 0.125~fs.
The modulus of the sum of the second and third contributions was below $2.1\times10^{-9}$ times the modulus of the first.
However, another stationary point at $A\simeq13.32$ has $\operatorname{Im}z_p=47.45$~meV.
Other intervals may therefore dominate in the infinite-time limit of linear theory.

For Fig.~\ref{fig:2}a, linear interpolation of the carrier-resolved log gain sampled every optical cycle gave the first recovery to unity after initial decay.
Across 75 points from $A_0=0.52$ to 2 in steps of 0.02, the maximum difference from the black dotted line was 2.87~fs.

\subsection*{Pair impulses under pulsed driving}\label{sec:impulses}
The vector potential envelope is $f(t)=\cos^2(\pi t/T_p)$ for $|t|\le T_p/2$ and zero otherwise.
With $T_p=274.68$~fs, $f^2(t)$ has a full width at half maximum of 100~fs.
Starting from the normal state at $t=-150$~fs, we applied an external pair source $\eta(t)=\mathcal I\delta_{\mathrm D}(t-s)$ with $\mathcal I=10^{-10}\,\mathrm{eV\,fs}$.
Until the impulse, $\kappa_{A\boldsymbol{k}}=0$ and $d_{A\boldsymbol{k}}=\tanh[\xi_{\boldsymbol{k}}/(2k_{\mathrm B}T_i)]$.
The impulse gives
\begin{equation}\label{eq:jump}
\begin{aligned}
\kappa_{A\boldsymbol{k}}(s^+)
&=\frac{i}{2}d_{A\boldsymbol{k}}(s^-)
\sin\!\left(\frac{2\mathcal I\phi_{\boldsymbol{k}}}{\hbar}\right),\\
d_{A\boldsymbol{k}}(s^+)
&=d_{A\boldsymbol{k}}(s^-)
\cos\!\left(\frac{2\mathcal I\phi_{\boldsymbol{k}}}{\hbar}\right).
\end{aligned}
\end{equation}
We integrated the full carrier-resolved Eq.~\eqref{eq:motion} by fourth-order Runge--Kutta with steps up to 0.04~fs.
Momentum sums used 768 energies with two-point quadrature over $\phi_{\boldsymbol{k}}^2$ at each energy.
For SV we used a common $s$ across branches, exploiting amplitude-reversal symmetry to average the complex pair amplitude over 216 points in $0<A<16$ before taking its modulus.

For each $X$ and $A_0$ in Fig.~\ref{fig:3}a,b, we optimized the impulse time $s$ by grid search,
\begin{equation}\label{eq:impulse}
s_X^*(A_0)=\underset{s}{\operatorname{arg\,max}}\;
\max_{\max(0,s)\le t\le T_p/2}|\Delta_X(t;s)|.
\end{equation}
We held $s_{X}^*$ fixed along each row.

Even without light, $|\Delta_X|$ transiently reaches about 1.67 times $|\Delta_X(s^+;s)|$.
We therefore define the pair-amplitude gain as $|\Delta_X(t;s)|/\Delta_{X,\mathrm{pr}}(s)$, where $\Delta_{X,\mathrm{pr}}(s)$ is the first local maximum of $|\Delta_X|$ within 5~fs after the impulse.
We compared fluences at the smallest sampled $A_0$ yielding a gain of at least 5 for $s=s_X^*$ during $0\le t\le T_p/2$.
Each curve was normalized separately at each $s$ in Extended Data Fig.~\ref{ed:2}b and at a common $s=s_{\mathrm{SV}}^*$ in Extended Data Fig.~\ref{ed:2}c.

\subsection*{Relaxation model and transverse current response}\label{sec:relaxation}
For Fig.~\ref{fig:3}c,d, we prepared the initial total pair field $\delta$, then removed the source at $t=0$ while switching the hopping to $t_h b_A$.
A static transverse probe $a_x(y)=a_q e^{iqy}$ applied from preparation throughout driving (subscript $\mathrm{pre}$) coupled to hopping along $x$ as a dimensionless Peierls phase.
We wrote the conjugate current change per site as $\delta j_x(q,t)=-K_{T,\mathrm{pre},A}(q,t)a_q$, taking $q\to0$ at each time.

We modeled electronic relaxation by supplementing Eq.~\eqref{eq:motion} with BGK-type relaxation terms~\cite{Bhatnagar1954} $-(\kappa_{A\boldsymbol{k}}-\kappa^B_{A\boldsymbol{k}})/\tau$ and $-(d_{A\boldsymbol{k}}-d^B_{A\boldsymbol{k}})/\tau$ for $\dot\kappa_{A\boldsymbol{k}}$ and $\dot d_{A\boldsymbol{k}}$, respectively.
The target is the thermal distribution of the instantaneous Floquet effective Hamiltonian constructed with the self-consistent $\Delta_A(t)$ at $T_B=300$~K,
\begin{equation}\label{eq:thermal}
\begin{aligned}
\xi^B_{A\boldsymbol{k}}&=b_A\epsilon_{\boldsymbol{k}}-\mu_{B,A}(t),\qquad
E^B_{A\boldsymbol{k}}=\sqrt{(\xi^B_{A\boldsymbol{k}})^2+
|\Delta_A|^2\phi_{\boldsymbol{k}}^2},\\
(\kappa^B_{A\boldsymbol{k}},d^B_{A\boldsymbol{k}})
&=\frac{\tanh[E^B_{A\boldsymbol{k}}/(2k_{\mathrm B}T_B)]}{E^B_{A\boldsymbol{k}}}
\left(\frac{\phi_{\boldsymbol{k}}\Delta_A}{2},\xi^B_{A\boldsymbol{k}}\right).
\end{aligned}
\end{equation}
We assumed a common relaxation time $\tau$ for occupations, anomalous correlations and current response.
We determined $\mu_{B,A}(t)$ by imposing $\sum_{\boldsymbol{k}}d^B_{A\boldsymbol{k}}=\sum_{\boldsymbol{k}}d_{A\boldsymbol{k}}$, thereby conserving the mean particle number in each branch.
Energy and individual pseudospin lengths are generally not conserved.

With $v_{A,x}=\partial_{k_x}(b_A\epsilon_{\boldsymbol{k}})$ and $m_{A,x}=\partial_{k_x}v_{A,x}$, the long-wavelength diamagnetic and paramagnetic terms $D_{x,A}$ and $P_{T,A}$ satisfy
\begin{equation}\label{eq:transverse}
\begin{aligned}
K_{T,\mathrm{pre},A}&=D_{x,A}-P_{T,A},\qquad
D_{x,A}=\frac{1}{N}\sum_{\boldsymbol{k}}m_{A,x}(1-d_{A\boldsymbol{k}}),\\
\dot P_{T,A}&=-\frac{P_{T,A}-P^B_{T,A}}{\tau},\qquad
P^B_{T,A}=-\frac{2}{N}\sum_{\boldsymbol{k}}v_{A,x}^2 f'_{T_B}(E^B_{A\boldsymbol{k}}),\\
P_{T,A}(0^+)&=-\frac{2}{N}\sum_{\boldsymbol{k}}v_{A,x}v_{0,x} f'_{T_i}(E_{\boldsymbol{k}}).
\end{aligned}
\end{equation}
Here, $f'_T$ is the energy derivative of the Fermi function.
For $\boldsymbol q=q\hat{\boldsymbol y}$, we define the occupation Fourier component as $n_{\boldsymbol{k}\sigma}(\boldsymbol q)=\operatorname{Tr}[\rho_A\hat c^\dagger_{\boldsymbol{k}-\boldsymbol q/2,\sigma}\hat c_{\boldsymbol{k}+\boldsymbol q/2,\sigma}]$.
In the long-wavelength limit, the probe-induced occupation difference $n_{\boldsymbol{k}\uparrow}(\boldsymbol q)-n_{-\boldsymbol{k}\downarrow}(\boldsymbol q)$ has terms linear in $a_q$ given by $-2a_q v_{0,x}f'_{T_i}(E_{\boldsymbol{k}})$ initially and $-2a_q v_{A,x}f'_{T_B}(E^B_{A\boldsymbol{k}})$ in the target distribution.
Multiplying the respective coefficients by $v_{A,x}$ and averaging over momentum gives $P_{T,A}(0^+)$ and $P^B_{T,A}$.
The linear response of the distribution is odd in $k_x$, so $\Delta_A$ and $\mu_{B,A}$ have no first-order changes.
Differentiating the relaxation target with respect to the probe yields $P^B_{T,A}$, which ensures diamagnetic–paramagnetic cancellation in the normal state.

Without relaxation, $P_{T,A}$ is constant.
For nearest-neighbor hopping, $m_{A,x}+m_{A,y}=-b_A\epsilon_{\boldsymbol{k}}$, so symmetry under interchange of $x,y$ gives a kinetic energy of $-2D_{x,A}$ per site.
Conservation of the postquench energy $-2D_{x,A}-|\Delta_A|^2/V_d$ yields the main-text identity.

Expanding in the initial total pair field $\delta$ at fixed $\mu_i$, we retained $\kappa$ and $\Delta$ to first order in $\delta$ and $d$, $\mu_{B,A}$ and the transverse response to second order.
We directly evaluated each branch's quadratic coefficient in
\begin{equation}\label{eq:coefficient}
K_{T,\mathrm{pre},A}(t;\delta)-K_{T,\mathrm{pre},A}(t;0)
=\delta^2 K_{T,\mathrm{pre},A}^{(2)}(t)+O(\delta^4).
\end{equation}
We averaged with $P_X(A)$ before normalizing to each source's value at $0^+$.
We used a $256\times256$ midpoint momentum grid and fourth-order Runge--Kutta integration with a 0.05~fs step.
In Fig.~\ref{fig:3}c,d, cubic spline interpolation used 601 equally spaced points over $-0.4027594\le b_A\le1$ plus the exact zero at $b_A=0$.
For SV, amplitude-reversal symmetry allowed composite Simpson integration over $0\le A\le32$ with step 0.005.

\subsection*{Exact diagonalization}\label{sec:ed}
For Fig.~\ref{fig:4}a,b we exactly diagonalized the high-frequency Floquet effective Hamiltonian $\hat{H}_A^{(\mathrm{F})}$ of the reduced $d$-wave BCS model without mean-field decoupling.
We used 17 electrons on a 20-site square lattice with period vectors $(4,2),(-2,4)$.
We evolved the initial canonical equilibrium state $\rho_{\mathrm{in}}$ of the undriven system at 300~K with $U_A(t)=\exp(-i\hat{H}_A^{(\mathrm{F})} t/\hbar)$, without a pair source or relaxation.

For each pair orbital $(\boldsymbol{k}\uparrow,-\boldsymbol{k}\downarrow)$, empty and doubly occupied states form a pseudospin $1/2$, and each singly occupied state has pseudospin zero~\cite{Anderson1958a}.
We absorbed the sign of $\phi_{\boldsymbol{k}}$ by a pseudospin rotation and grouped orbitals with identical $(\epsilon_{\boldsymbol{k}},|\phi_{\boldsymbol{k}}|)$.
The five groups participating in pair scattering contain $4,4,2,4,4$ orbitals in order of increasing $\epsilon_k$.
For $m$ orbitals, total pseudospin $\ell/2$ has multiplicity $\binom{2m}{m+\ell}-\binom{2m}{m+\ell+2}$.
We included all allowed total pseudospins.
For the two orbitals with $\phi_{\boldsymbol{k}}=0$, we retained each configuration's electron number, thermal weight and interbranch phases.
The largest of 4,626 blocks had dimension 233.
We discarded initial eigenstates with normalized thermal weights below $10^{-12}$ after accounting for multiplicities (total discarded weight $1.02\times10^{-12}$).
We renormalized the weights of the remaining 20 eigenstates in 16 blocks and used the full spectrum of each block for time evolution.

\subsection*{Classical bound and optimization of optical measurements}\label{sec:bound}
For classical light, amplitude-dependent postselection on arbitrary coherent-state mixtures gives a weighted average of $Q_A(t)$, bounded by $\max_A Q_A(t)$.
To match the SV mean photon number and success probability, we prepare coherent states at the maximizing amplitude $A_{\mathrm{opt}}(t)$ and $A_{\mathrm{rej}}=\sqrt{(A_0^2-pA_{\mathrm{opt}}^2)/(1-p)}$ with probabilities $p$ and $1-p$, respectively.
Accepting only the former attains the bound.
Since $J_0(A)$ spans its range up to its first minimum, we can choose $A_{\rm opt}\leq3.8317$.
For Fig.~\ref{fig:4}, $p(3.8317)^2<A_0^2$ ensures feasibility at all times.
Thus $Q_{\rm cl,\max}(t)=\max_A Q_A(t)$.
We scanned $J_0(A)$ over 4,097 points including both endpoints, refining candidate local maxima by golden-section search.
ED used 183-point Chebyshev interpolation.

For SV, we maximized the conditional pair correlation over measurement effects on the outgoing light at fixed success probability.
In the external-field approximation, we expanded the incident state as $\sum_i\sqrt{w_i}|i\rangle$ in the optical amplitude basis $|i\rangle$, with normalized quadrature weights $w_i$ for $A_i$.
We evolved the electrons independently in each branch.
With $U_i=U_{A_i}(t)$, the outgoing optical density matrix $R$ and the matrix $K_Q$ with the pair correlation inserted are
\begin{equation}\label{eq:optical}
\begin{aligned}
R_{ij}&=\sqrt{w_iw_j}\operatorname{Tr}_{\mathrm{el}}(U_i\rho_{\mathrm{in}}U_j^\dagger),\\
(K_Q)_{ij}&=\sqrt{w_iw_j}\operatorname{Tr}_{\mathrm{el}}(\hat Q U_i\rho_{\mathrm{in}}U_j^\dagger).
\end{aligned}
\end{equation}
In ED we multiplied $U_A$ by $\exp[iJ_0(A)\langle\hat T\rangle_i t/\hbar]$ using the initial mean kinetic energy $\langle\hat T\rangle_i=\operatorname{Tr}(\rho_{\mathrm{in}}\hat T)$.
This absorbs the branch phase common to all thermal components into the optical measurement basis, retaining component-dependent phase differences.
We combined the optical superposition of branches with identical $J_0(A)$ into one basis state since their electronic dynamics coincide.
By evenness of $J_0$, we normalized weights on $0\le A\le8A_0$, using 104-point Gaussian quadrature for the induced distribution of $J_0(A)$ in ED.

For a measurement effect $0\le E\le I$ representing success, $p=\operatorname{Tr}(ER)$ and $Q_E=\operatorname{Tr}(EK_Q)/p$.
Unconditionally, $Q_{\mathrm{SV}}=\operatorname{Tr}K_Q$.
At fixed $p$~\cite{Audenaert2008},
\begin{equation}\label{eq:optimum}
\max_{\substack{0\le E\le I\\ \operatorname{Tr}(ER)=p}} Q_E
=\min_{\lambda\in\mathbb R}\left\{\lambda+
\frac{1}{p}\operatorname{Tr}\big[(K_Q-\lambda R)_+\big]\right\}.
\end{equation}
The positive part $(\cdot)_+$ sets negative eigenvalues to zero.
At optimal $\lambda$, accepting the positive eigenspace of $K_Q-\lambda R$ and, if needed, partially accepting its null space gives equality~\cite{Jencova2010}.
Restricting to eigenvalues of $R$ above $10^{-14}$, we determined $\lambda$ by bisection and matched the success probability using a convex combination of the two projectors bracketing the boundary.
In ED, $Q_E$ differed from the dual upper bound computed on all quadrature nodes by less than $3\times10^{-12}$.

To derive Eq.~\eqref{eq:variance}, let $o$ be an outcome for the Hermitian electronic observable $\hat O$ and $s_E(o)$ the optical success probability given $o$.
Define $\mathbb E$ by sampling $A$ from $P_{\mathrm{SV}}$ and measuring $\hat O$ in branch $A$.
This auxiliary distribution preserves the unconditional marginal distribution of $o$, so $\mathbb E[s_E]=p$ and $\mathbb E[s_E o]=pO_E$.
From $\mathbb E[s_E O_A]\le p\max_A O_A$ and $\mathbb E[o-O_A\mid A]=0$ we obtain
\begin{equation}\label{eq:proof}
\begin{aligned}
p(O_E-\max_A O_A)
&\le \mathbb E[(s_E-p)(o-O_A)]\\
&\le\sqrt{p(1-p)\int dA\,P_{\mathrm{SV}}(A)\operatorname{Var}_A(\hat O)} .
\end{aligned}
\end{equation}
We used the Cauchy--Schwarz inequality and $\operatorname{Var}(s_E)\le p(1-p)$, which follows from $0\le s_E\le1$.

\subsection*{Collective pair modes and joint probability density}\label{sec:collective}
We derive the effective boson model of electron and hole pairs in Fig.~\ref{fig:4}b,c.
We express the reduced $d$-wave BCS model using Anderson pseudospins~\cite{Anderson1958a},
\begin{equation}\label{eq:spin}
S_{\boldsymbol{k}}^-=\hat c_{-\boldsymbol{k}\downarrow}\hat c_{\boldsymbol{k}\uparrow},\qquad
S_{\boldsymbol{k}}^z=(\hat n_{\boldsymbol{k}\uparrow}+\hat n_{-\boldsymbol{k}\downarrow}-1)/2.
\end{equation}
As in ED, we absorb the sign of $\phi_{\boldsymbol{k}}$ by rotation and combine pseudospins of $m_j$ orbitals sharing $(\epsilon_j,|\phi_j|)$ into $\boldsymbol S_j$.
Up to a constant,
\begin{equation}\label{eq:reduced}
\hat H_A^{(\mathrm{F})}=2J_0(A)\sum_j\epsilon_j S_j^z-V_d\hat Q,\qquad
\hat Q=\hat B_d^\dagger\hat B_d/N,\qquad
\hat B_d=\sum_j|\phi_j|S_j^- .
\end{equation}
These steps are exact.

Orbitals above and below the normal-state chemical potential $\mu$ form the particle ($\mathrm p$) and hole ($\mathrm h$) groups, respectively.
Adding a pair to an empty orbital creates an electron pair, and removing one from a doubly occupied orbital creates a hole pair.
For fixed group spin lengths $S_j$, we thus apply the Holstein--Primakoff (HP) transformation~\cite{Holstein1940} about opposite poles.
With bosons $b_j$ and $\hat n_j=b_j^\dagger b_j$,
\begin{equation}\label{eq:hp}
(S_j^z,S_j^-)=
\begin{cases}
(-S_j+\hat n_j,\ \sqrt{2S_j-\hat n_j}\,b_j),& j\in\mathrm p,\\
(S_j-\hat n_j,\ b_j^\dagger\sqrt{2S_j-\hat n_j}),& j\in\mathrm h .
\end{cases}
\end{equation}
This is exact in the physical space $0\le n_j\le2S_j$.
Groups with $S_j=0$ do not scatter pairs.

In the low-excitation regime ($n_j\ll2S_j$), replacing the HP square roots by $\sqrt{2S_j}$ neglects occupancy saturation and approximates $[S_j^-,S_j^+]=-2S_j^z$ by $\pm 2S_j$ ($+$ for $\mathrm{p}$, $-$ for $\mathrm{h}$).
To represent each group's thermally populated sectors by a single bosonic mode, we match the linearized commutator to its noninteracting normal-state expectation value, giving $2S_j^{\mathrm{eff}}=|\langle[S_j^-,S_j^+]\rangle_0|=m_j\left|\tanh\frac{\epsilon_j-\mu}{2k_{\mathrm B}T_i}\right|$.
This preserves each group's spectral weight in the bare normal-state pair susceptibility.
Here, $\mu=-0.19974617$~eV gives 17 electrons on average at 300~K on the same noninteracting 20-site lattice.

The separable pairing interaction selects one collective mode per sector ($\alpha=\mathrm p,\mathrm h$).
We perform an orthogonal change of basis $\{b_j\}_{j\in\alpha}\to\{a_\alpha,c_{\alpha1},\ldots\}$, with
\begin{equation}\label{eq:modesdef}
\nu_j=\frac{2S_j^{\mathrm{eff}}\phi_j^2}{N},
\qquad
u_\alpha=\sum_{j\in\alpha}\nu_j,\qquad
a_\alpha=\sum_{j\in\alpha}\sqrt{\frac{\nu_j}{u_\alpha}}\,b_j.
\end{equation}
Then $[a_\alpha,a_\beta^\dagger]=\delta_{\alpha\beta}$ and
\begin{equation}\label{eq:projection}
\hat B_d/\sqrt N\simeq\sqrt{u_{\mathrm p}}\,a_{\mathrm p}
+\sqrt{u_{\mathrm h}}\,a_{\mathrm h}^\dagger .
\end{equation}
The kinetic term, diagonal in the $b_j$ basis, generally couples $a_\alpha$ to the orthogonal modes $c_{\alpha\ell}$.
Projecting onto the two collective modes, $b_j\to\sqrt{\nu_j/u_\alpha}\,a_\alpha$, yields the kinetic term $2J_0(A)(\bar\epsilon_{\mathrm p}a_{\mathrm p}^\dagger a_{\mathrm p} -\bar\epsilon_{\mathrm h}a_{\mathrm h}^\dagger a_{\mathrm h})$ with $\bar\epsilon_\alpha=\sum_{j\in\alpha}\nu_j\epsilon_j/u_\alpha$.
We obtain $u_{\mathrm p}=0.17491184$, $u_{\mathrm h}=0.05934754$ and $\Delta\epsilon=\bar\epsilon_{\mathrm p}-\bar\epsilon_{\mathrm h}
=0.44436681$~eV.

The undriven kinetic energy cost $2\Delta\epsilon$ of pair transfer far exceeds the room-temperature thermal energy $k_{\mathrm B}T_i$.
We thus neglect thermal excitation of collective modes and start from the interacting ground state.
Number-conserving pair scattering creates or annihilates equal numbers of electron and hole pairs.
We restrict the dynamics to the subspace spanned by $|n,n\rangle$ reachable from the vacuum with no pair transfer.
Up to a constant,
\begin{equation}\label{eq:twomode}
\begin{aligned}
\hat H_A^{(2)}
={}&\left[J_0(A)\Delta\epsilon
-\frac{V_d}{2}(u_{\mathrm p}+u_{\mathrm h})\right]
(a_{\mathrm p}^\dagger a_{\mathrm p}
+a_{\mathrm h}^\dagger a_{\mathrm h})\\
&-V_d\sqrt{u_{\mathrm p}u_{\mathrm h}}
(a_{\mathrm p}^\dagger a_{\mathrm h}^\dagger
+a_{\mathrm p}a_{\mathrm h}).
\end{aligned}
\end{equation}
The Hamiltonian is symmetric in electron and hole pairs, but their unequal weights in the pair annihilation operator give $[\hat B_d,\hat B_d^\dagger]/N\simeq u_{\mathrm p}-u_{\mathrm h}\ne0$.
For simplicity, we set the commutator to $0$ by replacing $u_{\mathrm p}$ and $u_{\mathrm h}$ with $u=\sqrt{u_{\mathrm p}u_{\mathrm h}}=0.10188517$.
With $\gamma=V_du$,
\begin{equation}\label{eq:collective}
\begin{aligned}
\hat H_A^{\mathrm{coll}}
={}&[J_0(A)\Delta\epsilon-\gamma]
(a_{\mathrm p}^\dagger a_{\mathrm p}
+a_{\mathrm h}^\dagger a_{\mathrm h})\\
&-\gamma(a_{\mathrm p}^\dagger a_{\mathrm h}^\dagger
+a_{\mathrm p}a_{\mathrm h}).
\end{aligned}
\end{equation}
We did not fit this model to the ED results.

For each amplitude $A$, the quadratic boson Hamiltonian preserves the two-mode squeezed vacuum form of the matter state~\cite{Lyu2020b}.
Absorbing each branch's overall phase into the optical measurement basis gives $|\psi_A(t)\rangle=\sqrt{1-|z_A(t)|^2}\sum_{n=0}^{\infty}z_A(t)^n|n,n\rangle$.
The Schr\"odinger equation and undriven ground state give, respectively,
\begin{equation}\label{eq:squeezing}
\begin{aligned}
i\hbar\dot z_A&=2[J_0(A)\Delta\epsilon-\gamma]z_A-\gamma(1+z_A^2),\\
z_A(0)&=\frac{\gamma}{\Delta\epsilon-\gamma+
\sqrt{(\Delta\epsilon-\gamma)^2-\gamma^2}}.
\end{aligned}
\end{equation}
We evolved the state by a Bogoliubov transformation.
With $z_i=z_{A_i}(t)$, summing the geometric series over occupations gives
\begin{equation}\label{eq:kernels}
R_{ij}=\frac{\sqrt{w_iw_j(1-|z_i|^2)(1-|z_j|^2)}}{1-z_i z_j^*},\qquad
(K_Q)_{ij}=uR_{ij}\frac{(1+z_i)(1+z_j^*)}{1-z_i z_j^*}.
\end{equation}
We again optimized classical amplitudes and optical measurements independently.
Optical amplitude integration used Gauss--Legendre quadrature on 18 intervals with 10 points each, increasing to 14, 19 and 28 beyond 11, 14.5 and 17~fs, respectively.
We repeated ED with 128 quadrature points, degree-236 interpolation and thermal weight cutoff $10^{-15}$, and added 10 points per interval in the two-mode model.
At 14 test times, $W_Q$ changed by less than $5\times10^{-11}$ in both models.

Electron--hole symmetrization allows simultaneous diagonalization of the real and imaginary parts of the pair operator.
Define $x_\alpha=(a_\alpha+a_\alpha^\dagger)/\sqrt2$ and $p_\alpha=(a_\alpha-a_\alpha^\dagger)/(i\sqrt2)$.
Then $X_+=(x_{\mathrm p}+x_{\mathrm h})/\sqrt2$ and $P_-=(p_{\mathrm p}-p_{\mathrm h})/\sqrt2$ commute, and symmetrization gives $\hat B_d/\sqrt N=\sqrt u(X_++iP_-)$ and $\hat Q=u(X_+^2+P_-^2)=ur^2$.
In their joint eigenbasis,
\begin{equation}\label{eq:density}
\psi_A(r)=\frac{\sqrt{1-|z_A|^2}}{\sqrt{\pi}(1+z_A)}
e^{-\zeta_A r^2/2},\qquad
\zeta_A=\frac{1-z_A}{1+z_A}.
\end{equation}
With $v_i(r)=\sqrt{w_i}\psi_{A_i}(r)$, the densities per unit area are $D_E=v^\dagger E v/p$, $D_{\mathrm{SV}}=v^\dagger v$ and $D_{\mathrm{cl,max}}=|\psi_{A_{\mathrm{opt}}}|^2$, normalized by $\int_0^\infty 2\pi rD(r)\,dr=1$.
In Fig.~\ref{fig:4}c we divided each by its own maximum.

In Eq.~\eqref{eq:interference}, we choose complex coefficients to cancel the two wave functions at the origin.
As branches approach each other, $D_E\propto r^4e^{-\operatorname{Re}\zeta\,r^2}$, increasing $\langle r^2\rangle$ from $1/\operatorname{Re}\zeta$ for either branch to $3/\operatorname{Re}\zeta$ for their superposition.
This threefold enhancement is comparable to the ED peak of about 2.7 (Fig.~\ref{fig:4}b) but is not a general upper bound.

\subsection*{Use of artificial intelligence}
We used ChatGPT (OpenAI) to assist with manuscript preparation, explore analytical approaches, develop and debug numerical code, and design validation tests. We reviewed the derivations and code, verified the results and take full responsibility for the manuscript.

\section*{Data availability}
The data generated in this study are available from the corresponding author upon reasonable request.

\section*{Code availability}
The numerical codes used to generate the results of this study are available from the corresponding author upon reasonable request.

\bibliography{refs}

\begin{thebibliography}{47}%
\makeatletter
\providecommand \@ifxundefined [1]{%
 \@ifx{#1\undefined}
}%
\providecommand \@ifnum [1]{%
 \ifnum #1\expandafter \@firstoftwo
 \else \expandafter \@secondoftwo
 \fi
}%
\providecommand \@ifx [1]{%
 \ifx #1\expandafter \@firstoftwo
 \else \expandafter \@secondoftwo
 \fi
}%
\providecommand \natexlab [1]{#1}%
\providecommand \enquote  [1]{``#1''}%
\providecommand \bibnamefont  [1]{#1}%
\providecommand \bibfnamefont [1]{#1}%
\providecommand \citenamefont [1]{#1}%
\providecommand \href@noop [0]{\@secondoftwo}%
\providecommand \href [0]{\begingroup \@sanitize@url \@href}%
\providecommand \@href[1]{\@@startlink{#1}\@@href}%
\providecommand \@@href[1]{\endgroup#1\@@endlink}%
\providecommand \@sanitize@url [0]{\catcode `\\12\catcode `\$12\catcode `\&12\catcode `\#12\catcode `\^12\catcode `\_12\catcode `\%12\relax}%
\providecommand \@@startlink[1]{}%
\providecommand \@@endlink[0]{}%
\providecommand \url  [0]{\begingroup\@sanitize@url \@url }%
\providecommand \@url [1]{\endgroup\@href {#1}{\urlprefix }}%
\providecommand \urlprefix  [0]{URL }%
\providecommand \Eprint [0]{\href }%
\providecommand \doibase [0]{https://doi.org/}%
\providecommand \selectlanguage [0]{\@gobble}%
\providecommand \bibinfo  [0]{\@secondoftwo}%
\providecommand \bibfield  [0]{\@secondoftwo}%
\providecommand \translation [1]{[#1]}%
\providecommand \BibitemOpen [0]{}%
\providecommand \bibitemStop [0]{}%
\providecommand \bibitemNoStop [0]{.\EOS\space}%
\providecommand \EOS [0]{\spacefactor3000\relax}%
\providecommand \BibitemShut  [1]{\csname bibitem#1\endcsname}%
\let\auto@bib@innerbib\@empty
\bibitem [{\citenamefont {Fausti}\ \emph {et~al.}(2011)\citenamefont {Fausti}, \citenamefont {Tobey}, \citenamefont {Dean}, \citenamefont {Kaiser}, \citenamefont {Dienst}, \citenamefont {Hoffmann}, \citenamefont {Pyon}, \citenamefont {Takayama}, \citenamefont {Takagi},\ and\ \citenamefont {Cavalleri}}]{Fausti2011}%
  \BibitemOpen
  \bibfield  {author} {\bibinfo {author} {\bibfnamefont {D.}~\bibnamefont {Fausti}}, \bibinfo {author} {\bibfnamefont {R.~I.}\ \bibnamefont {Tobey}}, \bibinfo {author} {\bibfnamefont {N.}~\bibnamefont {Dean}}, \bibinfo {author} {\bibfnamefont {S.}~\bibnamefont {Kaiser}}, \bibinfo {author} {\bibfnamefont {A.}~\bibnamefont {Dienst}}, \bibinfo {author} {\bibfnamefont {M.~C.}\ \bibnamefont {Hoffmann}}, \bibinfo {author} {\bibfnamefont {S.}~\bibnamefont {Pyon}}, \bibinfo {author} {\bibfnamefont {T.}~\bibnamefont {Takayama}}, \bibinfo {author} {\bibfnamefont {H.}~\bibnamefont {Takagi}},\ and\ \bibinfo {author} {\bibfnamefont {A.}~\bibnamefont {Cavalleri}},\ }\bibfield  {title} {\bibinfo {title} {{Light-Induced Superconductivity in a Stripe-Ordered Cuprate}},\ }\href {https://doi.org/10.1126/science.1197294} {\bibfield  {journal} {\bibinfo  {journal} {Science{}}\ }\textbf {\bibinfo {volume} {331}},\ \bibinfo {pages} {189} (\bibinfo {year} {2011})}\BibitemShut {NoStop}%
\bibitem [{\citenamefont {Hu}\ \emph {et~al.}(2014)\citenamefont {Hu}, \citenamefont {Kaiser}, \citenamefont {Nicoletti}, \citenamefont {Hunt}, \citenamefont {Gierz}, \citenamefont {Hoffmann}, \citenamefont {{Le Tacon}}, \citenamefont {Loew}, \citenamefont {Keimer},\ and\ \citenamefont {Cavalleri}}]{Hu2014}%
  \BibitemOpen
  \bibfield  {author} {\bibinfo {author} {\bibfnamefont {W.}~\bibnamefont {Hu}}, \bibinfo {author} {\bibfnamefont {S.}~\bibnamefont {Kaiser}}, \bibinfo {author} {\bibfnamefont {D.}~\bibnamefont {Nicoletti}}, \bibinfo {author} {\bibfnamefont {C.~R.}\ \bibnamefont {Hunt}}, \bibinfo {author} {\bibfnamefont {I.}~\bibnamefont {Gierz}}, \bibinfo {author} {\bibfnamefont {M.~C.}\ \bibnamefont {Hoffmann}}, \bibinfo {author} {\bibfnamefont {M.}~\bibnamefont {{Le Tacon}}}, \bibinfo {author} {\bibfnamefont {T.}~\bibnamefont {Loew}}, \bibinfo {author} {\bibfnamefont {B.}~\bibnamefont {Keimer}},\ and\ \bibinfo {author} {\bibfnamefont {A.}~\bibnamefont {Cavalleri}},\ }\bibfield  {title} {\bibinfo {title} {{Optically enhanced coherent transport in YBa${}_2$Cu${}_3$O${}_{6.5}$ by ultrafast redistribution of interlayer coupling}},\ }\href {https://doi.org/10.1038/nmat3963} {\bibfield  {journal} {\bibinfo  {journal} {Nat. Mater.}\ }\textbf {\bibinfo {volume} {13}},\ \bibinfo {pages} {705} (\bibinfo {year} {2014})}\BibitemShut
  {NoStop}%
\bibitem [{\citenamefont {Mitrano}\ \emph {et~al.}(2016)\citenamefont {Mitrano}, \citenamefont {Cantaluppi}, \citenamefont {Nicoletti}, \citenamefont {Kaiser}, \citenamefont {Perucchi}, \citenamefont {Lupi}, \citenamefont {{Di Pietro}}, \citenamefont {Pontiroli}, \citenamefont {Ricc{\`{o}}}, \citenamefont {Clark}, \citenamefont {Jaksch},\ and\ \citenamefont {Cavalleri}}]{Mitrano2016}%
  \BibitemOpen
  \bibfield  {author} {\bibinfo {author} {\bibfnamefont {M.}~\bibnamefont {Mitrano}}, \bibinfo {author} {\bibfnamefont {A.}~\bibnamefont {Cantaluppi}}, \bibinfo {author} {\bibfnamefont {D.}~\bibnamefont {Nicoletti}}, \bibinfo {author} {\bibfnamefont {S.}~\bibnamefont {Kaiser}}, \bibinfo {author} {\bibfnamefont {A.}~\bibnamefont {Perucchi}}, \bibinfo {author} {\bibfnamefont {S.}~\bibnamefont {Lupi}}, \bibinfo {author} {\bibfnamefont {P.}~\bibnamefont {{Di Pietro}}}, \bibinfo {author} {\bibfnamefont {D.}~\bibnamefont {Pontiroli}}, \bibinfo {author} {\bibfnamefont {M.}~\bibnamefont {Ricc{\`{o}}}}, \bibinfo {author} {\bibfnamefont {S.~R.}\ \bibnamefont {Clark}}, \bibinfo {author} {\bibfnamefont {D.}~\bibnamefont {Jaksch}},\ and\ \bibinfo {author} {\bibfnamefont {A.}~\bibnamefont {Cavalleri}},\ }\bibfield  {title} {\bibinfo {title} {{Possible light-induced superconductivity in K${}_3$C${}_{60}$ at high temperature}},\ }\href {https://doi.org/10.1038/nature16522} {\bibfield  {journal} {\bibinfo  {journal} {Nature}\
  }\textbf {\bibinfo {volume} {530}},\ \bibinfo {pages} {461} (\bibinfo {year} {2016})}\BibitemShut {NoStop}%
\bibitem [{\citenamefont {Zhang}\ \emph {et~al.}(2020)\citenamefont {Zhang}, \citenamefont {Wang}, \citenamefont {Xiang}, \citenamefont {Yao}, \citenamefont {Liu}, \citenamefont {Shi}, \citenamefont {Lin}, \citenamefont {Dong}, \citenamefont {Wu},\ and\ \citenamefont {Wang}}]{Zhang2020g}%
  \BibitemOpen
  \bibfield  {author} {\bibinfo {author} {\bibfnamefont {S.~J.}\ \bibnamefont {Zhang}}, \bibinfo {author} {\bibfnamefont {Z.~X.}\ \bibnamefont {Wang}}, \bibinfo {author} {\bibfnamefont {H.}~\bibnamefont {Xiang}}, \bibinfo {author} {\bibfnamefont {X.}~\bibnamefont {Yao}}, \bibinfo {author} {\bibfnamefont {Q.~M.}\ \bibnamefont {Liu}}, \bibinfo {author} {\bibfnamefont {L.~Y.}\ \bibnamefont {Shi}}, \bibinfo {author} {\bibfnamefont {T.}~\bibnamefont {Lin}}, \bibinfo {author} {\bibfnamefont {T.}~\bibnamefont {Dong}}, \bibinfo {author} {\bibfnamefont {D.}~\bibnamefont {Wu}},\ and\ \bibinfo {author} {\bibfnamefont {N.~L.}\ \bibnamefont {Wang}},\ }\bibfield  {title} {\bibinfo {title} {{Photoinduced nonequilibrium response in underdoped {YBa$_2$Cu$_3$O$_{6+x}$} probed by time-resolved terahertz spectroscopy}},\ }\href {https://doi.org/10.1103/PhysRevX.10.011056} {\bibfield  {journal} {\bibinfo  {journal} {Phys. Rev. X}\ }\textbf {\bibinfo {volume} {10}},\ \bibinfo {pages} {011056} (\bibinfo {year} {2020})}\BibitemShut
  {NoStop}%
\bibitem [{\citenamefont {Ido}\ \emph {et~al.}(2017)\citenamefont {Ido}, \citenamefont {Ohgoe},\ and\ \citenamefont {Imada}}]{Ido2017}%
  \BibitemOpen
  \bibfield  {author} {\bibinfo {author} {\bibfnamefont {K.}~\bibnamefont {Ido}}, \bibinfo {author} {\bibfnamefont {T.}~\bibnamefont {Ohgoe}},\ and\ \bibinfo {author} {\bibfnamefont {M.}~\bibnamefont {Imada}},\ }\bibfield  {title} {\bibinfo {title} {{Correlation-induced superconductivity dynamically stabilized and enhanced by laser irradiation}},\ }\href {https://doi.org/10.1126/sciadv.1700718} {\bibfield  {journal} {\bibinfo  {journal} {Sci. Adv.}\ }\textbf {\bibinfo {volume} {3}},\ \bibinfo {pages} {e1700718} (\bibinfo {year} {2017})}\BibitemShut {NoStop}%
\bibitem [{\citenamefont {Dasari}\ and\ \citenamefont {Eckstein}(2018)}]{Dasari2018c}%
  \BibitemOpen
  \bibfield  {author} {\bibinfo {author} {\bibfnamefont {N.}~\bibnamefont {Dasari}}\ and\ \bibinfo {author} {\bibfnamefont {M.}~\bibnamefont {Eckstein}},\ }\bibfield  {title} {\bibinfo {title} {{Transient Floquet engineering of superconductivity}},\ }\href {https://doi.org/10.1103/PhysRevB.98.235149} {\bibfield  {journal} {\bibinfo  {journal} {Phys. Rev. B}\ }\textbf {\bibinfo {volume} {98}},\ \bibinfo {pages} {235149} (\bibinfo {year} {2018})}\BibitemShut {NoStop}%
\bibitem [{\citenamefont {Chou}\ \emph {et~al.}(2024)\citenamefont {Chou}, \citenamefont {F{\"{o}}rst}, \citenamefont {Fechner}, \citenamefont {Henstridge}, \citenamefont {Roy}, \citenamefont {Buzzi}, \citenamefont {Nicoletti}, \citenamefont {Liu}, \citenamefont {Nakata}, \citenamefont {Keimer},\ and\ \citenamefont {Cavalleri}}]{Chou2024}%
  \BibitemOpen
  \bibfield  {author} {\bibinfo {author} {\bibfnamefont {T.-H.}\ \bibnamefont {Chou}}, \bibinfo {author} {\bibfnamefont {M.}~\bibnamefont {F{\"{o}}rst}}, \bibinfo {author} {\bibfnamefont {M.}~\bibnamefont {Fechner}}, \bibinfo {author} {\bibfnamefont {M.}~\bibnamefont {Henstridge}}, \bibinfo {author} {\bibfnamefont {S.}~\bibnamefont {Roy}}, \bibinfo {author} {\bibfnamefont {M.}~\bibnamefont {Buzzi}}, \bibinfo {author} {\bibfnamefont {D.}~\bibnamefont {Nicoletti}}, \bibinfo {author} {\bibfnamefont {Y.}~\bibnamefont {Liu}}, \bibinfo {author} {\bibfnamefont {S.}~\bibnamefont {Nakata}}, \bibinfo {author} {\bibfnamefont {B.}~\bibnamefont {Keimer}},\ and\ \bibinfo {author} {\bibfnamefont {A.}~\bibnamefont {Cavalleri}},\ }\bibfield  {title} {\bibinfo {title} {{Ultrafast Raman thermometry in driven ${\mathrm{YBa}}_{2}{\mathrm{C}\mathrm{u}}_{3}{\mathrm{O}}_{6.48}$}},\ }\href {https://doi.org/10.1103/PhysRevB.109.195141} {\bibfield  {journal} {\bibinfo  {journal} {Phys. Rev. B}\ }\textbf {\bibinfo {volume} {109}},\
  \bibinfo {pages} {195141} (\bibinfo {year} {2024})}\BibitemShut {NoStop}%
\bibitem [{\citenamefont {Dunlap}\ and\ \citenamefont {Kenkre}(1986)}]{Dunlap1986}%
  \BibitemOpen
  \bibfield  {author} {\bibinfo {author} {\bibfnamefont {D.~H.}\ \bibnamefont {Dunlap}}\ and\ \bibinfo {author} {\bibfnamefont {V.~M.}\ \bibnamefont {Kenkre}},\ }\bibfield  {title} {\bibinfo {title} {{Dynamic localization of a charged particle moving under the influence of an electric field}},\ }\href {https://doi.org/10.1103/PhysRevB.34.3625} {\bibfield  {journal} {\bibinfo  {journal} {Phys. Rev. B}\ }\textbf {\bibinfo {volume} {34}},\ \bibinfo {pages} {3625} (\bibinfo {year} {1986})}\BibitemShut {NoStop}%
\bibitem [{\citenamefont {Spasibko}\ \emph {et~al.}(2017)\citenamefont {Spasibko}, \citenamefont {Kopylov}, \citenamefont {Krutyanskiy}, \citenamefont {Murzina}, \citenamefont {Leuchs},\ and\ \citenamefont {Chekhova}}]{Spasibko2017a}%
  \BibitemOpen
  \bibfield  {author} {\bibinfo {author} {\bibfnamefont {K.~Y.}\ \bibnamefont {Spasibko}}, \bibinfo {author} {\bibfnamefont {D.~A.}\ \bibnamefont {Kopylov}}, \bibinfo {author} {\bibfnamefont {V.~L.}\ \bibnamefont {Krutyanskiy}}, \bibinfo {author} {\bibfnamefont {T.~V.}\ \bibnamefont {Murzina}}, \bibinfo {author} {\bibfnamefont {G.}~\bibnamefont {Leuchs}},\ and\ \bibinfo {author} {\bibfnamefont {M.~V.}\ \bibnamefont {Chekhova}},\ }\bibfield  {title} {\bibinfo {title} {{Multiphoton Effects Enhanced due to Ultrafast Photon-Number Fluctuations}},\ }\href {https://doi.org/10.1103/PhysRevLett.119.223603} {\bibfield  {journal} {\bibinfo  {journal} {Phys. Rev. Lett.}\ }\textbf {\bibinfo {volume} {119}},\ \bibinfo {pages} {223603} (\bibinfo {year} {2017})}\BibitemShut {NoStop}%
\bibitem [{\citenamefont {Gorlach}\ \emph {et~al.}(2023)\citenamefont {Gorlach}, \citenamefont {Tzur}, \citenamefont {Birk}, \citenamefont {Kr{\"{u}}ger}, \citenamefont {Rivera}, \citenamefont {Cohen},\ and\ \citenamefont {Kaminer}}]{Gorlach2023}%
  \BibitemOpen
  \bibfield  {author} {\bibinfo {author} {\bibfnamefont {A.}~\bibnamefont {Gorlach}}, \bibinfo {author} {\bibfnamefont {M.~E.}\ \bibnamefont {Tzur}}, \bibinfo {author} {\bibfnamefont {M.}~\bibnamefont {Birk}}, \bibinfo {author} {\bibfnamefont {M.}~\bibnamefont {Kr{\"{u}}ger}}, \bibinfo {author} {\bibfnamefont {N.}~\bibnamefont {Rivera}}, \bibinfo {author} {\bibfnamefont {O.}~\bibnamefont {Cohen}},\ and\ \bibinfo {author} {\bibfnamefont {I.}~\bibnamefont {Kaminer}},\ }\bibfield  {title} {\bibinfo {title} {{High-harmonic generation driven by quantum light}},\ }\href {https://doi.org/10.1038/s41567-023-02127-y} {\bibfield  {journal} {\bibinfo  {journal} {Nat. Phys.}\ }\textbf {\bibinfo {volume} {19}},\ \bibinfo {pages} {1689} (\bibinfo {year} {2023})}\BibitemShut {NoStop}%
\bibitem [{\citenamefont {Heimerl}\ \emph {et~al.}(2025)\citenamefont {Heimerl}, \citenamefont {Rasputnyi}, \citenamefont {P{\"{o}}lloth}, \citenamefont {Meier}, \citenamefont {Chekhova},\ and\ \citenamefont {Hommelhoff}}]{Heimerl2025}%
  \BibitemOpen
  \bibfield  {author} {\bibinfo {author} {\bibfnamefont {J.}~\bibnamefont {Heimerl}}, \bibinfo {author} {\bibfnamefont {A.}~\bibnamefont {Rasputnyi}}, \bibinfo {author} {\bibfnamefont {J.}~\bibnamefont {P{\"{o}}lloth}}, \bibinfo {author} {\bibfnamefont {S.}~\bibnamefont {Meier}}, \bibinfo {author} {\bibfnamefont {M.}~\bibnamefont {Chekhova}},\ and\ \bibinfo {author} {\bibfnamefont {P.}~\bibnamefont {Hommelhoff}},\ }\bibfield  {title} {\bibinfo {title} {{Quantum light drives electrons strongly at metal needle tips}},\ }\href {https://doi.org/10.1038/s41567-025-03087-1} {\bibfield  {journal} {\bibinfo  {journal} {Nat. Phys.}\ }\textbf {\bibinfo {volume} {21}},\ \bibinfo {pages} {1899} (\bibinfo {year} {2025})}\BibitemShut {NoStop}%
\bibitem [{\citenamefont {Rasputnyi}\ \emph {et~al.}(2024)\citenamefont {Rasputnyi}, \citenamefont {Chen}, \citenamefont {Birk}, \citenamefont {Cohen}, \citenamefont {Kaminer}, \citenamefont {Kr{\"{u}}ger}, \citenamefont {Seletskiy}, \citenamefont {Chekhova},\ and\ \citenamefont {Tani}}]{Rasputnyi2024a}%
  \BibitemOpen
  \bibfield  {author} {\bibinfo {author} {\bibfnamefont {A.}~\bibnamefont {Rasputnyi}}, \bibinfo {author} {\bibfnamefont {Z.}~\bibnamefont {Chen}}, \bibinfo {author} {\bibfnamefont {M.}~\bibnamefont {Birk}}, \bibinfo {author} {\bibfnamefont {O.}~\bibnamefont {Cohen}}, \bibinfo {author} {\bibfnamefont {I.}~\bibnamefont {Kaminer}}, \bibinfo {author} {\bibfnamefont {M.}~\bibnamefont {Kr{\"{u}}ger}}, \bibinfo {author} {\bibfnamefont {D.}~\bibnamefont {Seletskiy}}, \bibinfo {author} {\bibfnamefont {M.}~\bibnamefont {Chekhova}},\ and\ \bibinfo {author} {\bibfnamefont {F.}~\bibnamefont {Tani}},\ }\bibfield  {title} {\bibinfo {title} {{High-harmonic generation by a bright squeezed vacuum}},\ }\href {https://doi.org/10.1038/s41567-024-02659-x} {\bibfield  {journal} {\bibinfo  {journal} {Nat. Phys.}\ }\textbf {\bibinfo {volume} {20}},\ \bibinfo {pages} {1960} (\bibinfo {year} {2024})}\BibitemShut {NoStop}%
\bibitem [{\citenamefont {Imai}(2026{\natexlab{a}})}]{Imai2026a}%
  \BibitemOpen
  \bibfield  {author} {\bibinfo {author} {\bibfnamefont {S.}~\bibnamefont {Imai}},\ }\bibfield  {title} {\bibinfo {title} {{Heralded ultrafast generation of macroscopic quantum states in matter with bright squeezed vacuum light}},\ }\href {https://doi.org/10.1088/1367-2630/ae868e} {\bibfield  {journal} {\bibinfo  {journal} {New J. Phys.}\ }\textbf {\bibinfo {volume} {28}},\ \bibinfo {pages} {074506} (\bibinfo {year} {2026}{\natexlab{a}})}\BibitemShut {NoStop}%
\bibitem [{\citenamefont {Forbes}\ \emph {et~al.}(2025)\citenamefont {Forbes}, \citenamefont {Ghafari}, \citenamefont {Deacon}, \citenamefont {Singh}, \citenamefont {Lavie}, \citenamefont {Yard}, \citenamefont {Shaw}, \citenamefont {Laing},\ and\ \citenamefont {Tischler}}]{Forbes2025}%
  \BibitemOpen
  \bibfield  {author} {\bibinfo {author} {\bibfnamefont {I.}~\bibnamefont {Forbes}}, \bibinfo {author} {\bibfnamefont {F.}~\bibnamefont {Ghafari}}, \bibinfo {author} {\bibfnamefont {E.~C.~R.}\ \bibnamefont {Deacon}}, \bibinfo {author} {\bibfnamefont {S.~P.}\ \bibnamefont {Singh}}, \bibinfo {author} {\bibfnamefont {E.}~\bibnamefont {Lavie}}, \bibinfo {author} {\bibfnamefont {P.}~\bibnamefont {Yard}}, \bibinfo {author} {\bibfnamefont {R.~D.}\ \bibnamefont {Shaw}}, \bibinfo {author} {\bibfnamefont {A.}~\bibnamefont {Laing}},\ and\ \bibinfo {author} {\bibfnamefont {N.}~\bibnamefont {Tischler}},\ }\bibfield  {title} {\bibinfo {title} {{Heralded generation of entanglement with photons}},\ }\href {https://doi.org/10.1088/1361-6633/adf85e} {\bibfield  {journal} {\bibinfo  {journal} {Rep. Prog. Phys.}\ }\textbf {\bibinfo {volume} {88}},\ \bibinfo {pages} {086002} (\bibinfo {year} {2025})}\BibitemShut {NoStop}%
\bibitem [{\citenamefont {Velez}\ \emph {et~al.}(2019)\citenamefont {Velez}, \citenamefont {Seibold}, \citenamefont {Kipfer}, \citenamefont {Anderson}, \citenamefont {Sudhir},\ and\ \citenamefont {Galland}}]{Velez2019}%
  \BibitemOpen
  \bibfield  {author} {\bibinfo {author} {\bibfnamefont {S.~T.}\ \bibnamefont {Velez}}, \bibinfo {author} {\bibfnamefont {K.}~\bibnamefont {Seibold}}, \bibinfo {author} {\bibfnamefont {N.}~\bibnamefont {Kipfer}}, \bibinfo {author} {\bibfnamefont {M.~D.}\ \bibnamefont {Anderson}}, \bibinfo {author} {\bibfnamefont {V.}~\bibnamefont {Sudhir}},\ and\ \bibinfo {author} {\bibfnamefont {C.}~\bibnamefont {Galland}},\ }\bibfield  {title} {\bibinfo {title} {{Preparation and Decay of a Single Quantum of Vibration at Ambient Conditions}},\ }\href {https://doi.org/10.1103/PhysRevX.9.041007} {\bibfield  {journal} {\bibinfo  {journal} {Phys. Rev. X}\ }\textbf {\bibinfo {volume} {9}},\ \bibinfo {pages} {041007} (\bibinfo {year} {2019})}\BibitemShut {NoStop}%
\bibitem [{\citenamefont {Keimer}\ \emph {et~al.}(2015)\citenamefont {Keimer}, \citenamefont {Kivelson}, \citenamefont {Norman}, \citenamefont {Uchida},\ and\ \citenamefont {Zaanen}}]{Keimer2015}%
  \BibitemOpen
  \bibfield  {author} {\bibinfo {author} {\bibfnamefont {B.}~\bibnamefont {Keimer}}, \bibinfo {author} {\bibfnamefont {S.~A.}\ \bibnamefont {Kivelson}}, \bibinfo {author} {\bibfnamefont {M.~R.}\ \bibnamefont {Norman}}, \bibinfo {author} {\bibfnamefont {S.}~\bibnamefont {Uchida}},\ and\ \bibinfo {author} {\bibfnamefont {J.}~\bibnamefont {Zaanen}},\ }\bibfield  {title} {\bibinfo {title} {{From quantum matter to high-temperature superconductivity in copper oxides}},\ }\href {https://doi.org/10.1038/nature14165} {\bibfield  {journal} {\bibinfo  {journal} {Nature}\ }\textbf {\bibinfo {volume} {518}},\ \bibinfo {pages} {179} (\bibinfo {year} {2015})}\BibitemShut {NoStop}%
\bibitem [{\citenamefont {Tsuji}\ and\ \citenamefont {Aoki}(2015)}]{Tsuji2015a}%
  \BibitemOpen
  \bibfield  {author} {\bibinfo {author} {\bibfnamefont {N.}~\bibnamefont {Tsuji}}\ and\ \bibinfo {author} {\bibfnamefont {H.}~\bibnamefont {Aoki}},\ }\bibfield  {title} {\bibinfo {title} {{Theory of Anderson pseudospin resonance with Higgs mode in superconductors}},\ }\href {https://doi.org/10.1103/PhysRevB.92.064508} {\bibfield  {journal} {\bibinfo  {journal} {Phys. Rev. B}\ }\textbf {\bibinfo {volume} {92}},\ \bibinfo {pages} {064508} (\bibinfo {year} {2015})}\BibitemShut {NoStop}%
\bibitem [{\citenamefont {Eckardt}\ and\ \citenamefont {Anisimovas}(2015)}]{Eckardt2015}%
  \BibitemOpen
  \bibfield  {author} {\bibinfo {author} {\bibfnamefont {A.}~\bibnamefont {Eckardt}}\ and\ \bibinfo {author} {\bibfnamefont {E.}~\bibnamefont {Anisimovas}},\ }\bibfield  {title} {\bibinfo {title} {{High-frequency approximation for periodically driven quantum systems from a Floquet-space perspective}},\ }\href {https://doi.org/10.1088/1367-2630/17/9/093039} {\bibfield  {journal} {\bibinfo  {journal} {New J. Phys.}\ }\textbf {\bibinfo {volume} {17}},\ \bibinfo {pages} {093039} (\bibinfo {year} {2015})}\BibitemShut {NoStop}%
\bibitem [{\citenamefont {Oka}\ and\ \citenamefont {Kitamura}(2019)}]{Oka2019}%
  \BibitemOpen
  \bibfield  {author} {\bibinfo {author} {\bibfnamefont {T.}~\bibnamefont {Oka}}\ and\ \bibinfo {author} {\bibfnamefont {S.}~\bibnamefont {Kitamura}},\ }\bibfield  {title} {\bibinfo {title} {{Floquet Engineering of Quantum Materials}},\ }\href {https://doi.org/10.1146/annurev-conmatphys-031218-013423} {\bibfield  {journal} {\bibinfo  {journal} {Annu. Rev. Condens. Matter Phys.}\ }\textbf {\bibinfo {volume} {10}},\ \bibinfo {pages} {387} (\bibinfo {year} {2019})}\BibitemShut {NoStop}%
\bibitem [{\citenamefont {Barankov}\ and\ \citenamefont {Levitov}(2006)}]{Barankov2006}%
  \BibitemOpen
  \bibfield  {author} {\bibinfo {author} {\bibfnamefont {R.~A.}\ \bibnamefont {Barankov}}\ and\ \bibinfo {author} {\bibfnamefont {L.~S.}\ \bibnamefont {Levitov}},\ }\bibfield  {title} {\bibinfo {title} {{Dynamical selection in developing fermionic pairing}},\ }\href {https://doi.org/10.1103/PhysRevA.73.033614} {\bibfield  {journal} {\bibinfo  {journal} {Phys. Rev. A}\ }\textbf {\bibinfo {volume} {73}},\ \bibinfo {pages} {033614} (\bibinfo {year} {2006})}\BibitemShut {NoStop}%
\bibitem [{\citenamefont {Dehghani}\ and\ \citenamefont {Mitra}(2017)}]{Dehghani2017}%
  \BibitemOpen
  \bibfield  {author} {\bibinfo {author} {\bibfnamefont {H.}~\bibnamefont {Dehghani}}\ and\ \bibinfo {author} {\bibfnamefont {A.}~\bibnamefont {Mitra}},\ }\bibfield  {title} {\bibinfo {title} {{Dynamical generation of superconducting order of different symmetries in hexagonal lattices}},\ }\href {https://doi.org/10.1103/PhysRevB.96.195110} {\bibfield  {journal} {\bibinfo  {journal} {Phys. Rev. B}\ }\textbf {\bibinfo {volume} {96}},\ \bibinfo {pages} {195110} (\bibinfo {year} {2017})}\BibitemShut {NoStop}%
\bibitem [{\citenamefont {Huerre}\ and\ \citenamefont {Monkewitz}(1990)}]{Huerre1990}%
  \BibitemOpen
  \bibfield  {author} {\bibinfo {author} {\bibfnamefont {P.}~\bibnamefont {Huerre}}\ and\ \bibinfo {author} {\bibfnamefont {P.~A.}\ \bibnamefont {Monkewitz}},\ }\bibfield  {title} {\bibinfo {title} {{Local and Global Instabilities in Spatially Developing Flows}},\ }\href {https://doi.org/10.1146/annurev.fl.22.010190.002353} {\bibfield  {journal} {\bibinfo  {journal} {Annu. Rev. Fluid Mech.}\ }\textbf {\bibinfo {volume} {22}},\ \bibinfo {pages} {473} (\bibinfo {year} {1990})}\BibitemShut {NoStop}%
\bibitem [{\citenamefont {Wang}\ \emph {et~al.}(2021)\citenamefont {Wang}, \citenamefont {Shi},\ and\ \citenamefont {Chen}}]{Wang2021k}%
  \BibitemOpen
  \bibfield  {author} {\bibinfo {author} {\bibfnamefont {Y.}~\bibnamefont {Wang}}, \bibinfo {author} {\bibfnamefont {T.}~\bibnamefont {Shi}},\ and\ \bibinfo {author} {\bibfnamefont {C.-C.}\ \bibnamefont {Chen}},\ }\bibfield  {title} {\bibinfo {title} {{Fluctuating Nature of Light-Enhanced $d$-Wave Superconductivity: A Time-Dependent Variational Non-Gaussian Exact Diagonalization Study}},\ }\href {https://doi.org/10.1103/PhysRevX.11.041028} {\bibfield  {journal} {\bibinfo  {journal} {Phys. Rev. X}\ }\textbf {\bibinfo {volume} {11}},\ \bibinfo {pages} {041028} (\bibinfo {year} {2021})}\BibitemShut {NoStop}%
\bibitem [{\citenamefont {Fava}\ \emph {et~al.}(2024)\citenamefont {Fava}, \citenamefont {{De Vecchi}}, \citenamefont {Jotzu}, \citenamefont {Buzzi}, \citenamefont {Gebert}, \citenamefont {Liu}, \citenamefont {Keimer},\ and\ \citenamefont {Cavalleri}}]{Fava2024a}%
  \BibitemOpen
  \bibfield  {author} {\bibinfo {author} {\bibfnamefont {S.}~\bibnamefont {Fava}}, \bibinfo {author} {\bibfnamefont {G.}~\bibnamefont {{De Vecchi}}}, \bibinfo {author} {\bibfnamefont {G.}~\bibnamefont {Jotzu}}, \bibinfo {author} {\bibfnamefont {M.}~\bibnamefont {Buzzi}}, \bibinfo {author} {\bibfnamefont {T.}~\bibnamefont {Gebert}}, \bibinfo {author} {\bibfnamefont {Y.}~\bibnamefont {Liu}}, \bibinfo {author} {\bibfnamefont {B.}~\bibnamefont {Keimer}},\ and\ \bibinfo {author} {\bibfnamefont {A.}~\bibnamefont {Cavalleri}},\ }\bibfield  {title} {\bibinfo {title} {{Magnetic field expulsion in optically driven {YBa$_{2}$Cu$_{3}$O$_{6.48}$}}},\ }\href {https://doi.org/10.1038/s41586-024-07635-2} {\bibfield  {journal} {\bibinfo  {journal} {Nature}\ }\textbf {\bibinfo {volume} {632}},\ \bibinfo {pages} {75} (\bibinfo {year} {2024})}\BibitemShut {NoStop}%
\bibitem [{\citenamefont {Michael}\ \emph {et~al.}(2026)\citenamefont {Michael}, \citenamefont {{De Santis}}, \citenamefont {Demler},\ and\ \citenamefont {Lee}}]{Michael2026}%
  \BibitemOpen
  \bibfield  {author} {\bibinfo {author} {\bibfnamefont {M.~H.}\ \bibnamefont {Michael}}, \bibinfo {author} {\bibfnamefont {D.}~\bibnamefont {{De Santis}}}, \bibinfo {author} {\bibfnamefont {E.~A.}\ \bibnamefont {Demler}},\ and\ \bibinfo {author} {\bibfnamefont {P.~A.}\ \bibnamefont {Lee}},\ }\bibfield  {title} {\bibinfo {title} {{Flux-Floquet Instability in Fluctuating Superconductors}},\ }\href {https://doi.org/10.1103/tq9r-g727} {\bibfield  {journal} {\bibinfo  {journal} {Phys. Rev. X}\ }\textbf {\bibinfo {volume} {16}},\ \bibinfo {pages} {031055} (\bibinfo {year} {2026})}\BibitemShut {NoStop}%
\bibitem [{\citenamefont {Scalapino}\ \emph {et~al.}(1993)\citenamefont {Scalapino}, \citenamefont {White},\ and\ \citenamefont {Zhang}}]{Scalapino1993}%
  \BibitemOpen
  \bibfield  {author} {\bibinfo {author} {\bibfnamefont {D.~J.}\ \bibnamefont {Scalapino}}, \bibinfo {author} {\bibfnamefont {S.~R.}\ \bibnamefont {White}},\ and\ \bibinfo {author} {\bibfnamefont {S.}~\bibnamefont {Zhang}},\ }\bibfield  {title} {\bibinfo {title} {{Insulator, metal, or superconductor: The criteria}},\ }\href {https://doi.org/10.1103/PhysRevB.47.7995} {\bibfield  {journal} {\bibinfo  {journal} {Phys. Rev. B}\ }\textbf {\bibinfo {volume} {47}},\ \bibinfo {pages} {7995} (\bibinfo {year} {1993})}\BibitemShut {NoStop}%
\bibitem [{\citenamefont {Seibold}\ \emph {et~al.}(2022)\citenamefont {Seibold}, \citenamefont {Castellani},\ and\ \citenamefont {Lorenzana}}]{Seibold2022}%
  \BibitemOpen
  \bibfield  {author} {\bibinfo {author} {\bibfnamefont {G.}~\bibnamefont {Seibold}}, \bibinfo {author} {\bibfnamefont {C.}~\bibnamefont {Castellani}},\ and\ \bibinfo {author} {\bibfnamefont {J.}~\bibnamefont {Lorenzana}},\ }\bibfield  {title} {\bibinfo {title} {{Adiabatic transition from a BCS superconductor to a Fermi liquid and phase dynamics}},\ }\href {https://doi.org/10.1103/PhysRevB.105.184513} {\bibfield  {journal} {\bibinfo  {journal} {Phys. Rev. B}\ }\textbf {\bibinfo {volume} {105}},\ \bibinfo {pages} {184513} (\bibinfo {year} {2022})}\BibitemShut {NoStop}%
\bibitem [{\citenamefont {Yang}\ \emph {et~al.}(2026)\citenamefont {Yang}, \citenamefont {Cao}, \citenamefont {Kennes},\ and\ \citenamefont {Sun}}]{Yang2026a}%
  \BibitemOpen
  \bibfield  {author} {\bibinfo {author} {\bibfnamefont {Q.}~\bibnamefont {Yang}}, \bibinfo {author} {\bibfnamefont {Y.}~\bibnamefont {Cao}}, \bibinfo {author} {\bibfnamefont {D.~M.}\ \bibnamefont {Kennes}},\ and\ \bibinfo {author} {\bibfnamefont {Z.}~\bibnamefont {Sun}},\ }\bibfield  {title} {\bibinfo {title} {{Supercurrent growth in nonequilibrium superconductors}},\ }\href {https://doi.org/10.1103/k51b-lgsk} {\bibfield  {journal} {\bibinfo  {journal} {Phys. Rev. B}\ }\textbf {\bibinfo {volume} {113}},\ \bibinfo {pages} {094518} (\bibinfo {year} {2026})}\BibitemShut {NoStop}%
\bibitem [{\citenamefont {Sudarshan}(1963)}]{Sudarshan1963}%
  \BibitemOpen
  \bibfield  {author} {\bibinfo {author} {\bibfnamefont {E.~C.~G.}\ \bibnamefont {Sudarshan}},\ }\bibfield  {title} {\bibinfo {title} {{Equivalence of Semiclassical and Quantum Mechanical Descriptions of Statistical Light Beams}},\ }\href {https://doi.org/10.1103/PhysRevLett.10.277} {\bibfield  {journal} {\bibinfo  {journal} {Phys. Rev. Lett.}\ }\textbf {\bibinfo {volume} {10}},\ \bibinfo {pages} {277} (\bibinfo {year} {1963})}\BibitemShut {NoStop}%
\bibitem [{\citenamefont {Glauber}(1963)}]{Glauber1963a}%
  \BibitemOpen
  \bibfield  {author} {\bibinfo {author} {\bibfnamefont {R.~J.}\ \bibnamefont {Glauber}},\ }\bibfield  {title} {\bibinfo {title} {{Coherent and Incoherent States of the Radiation Field}},\ }\href {https://doi.org/10.1103/PhysRev.131.2766} {\bibfield  {journal} {\bibinfo  {journal} {Phys. Rev.}\ }\textbf {\bibinfo {volume} {131}},\ \bibinfo {pages} {2766} (\bibinfo {year} {1963})}\BibitemShut {NoStop}%
\bibitem [{\citenamefont {Manceau}\ \emph {et~al.}(2017)\citenamefont {Manceau}, \citenamefont {Leuchs}, \citenamefont {Khalili},\ and\ \citenamefont {Chekhova}}]{Manceau2017}%
  \BibitemOpen
  \bibfield  {author} {\bibinfo {author} {\bibfnamefont {M.}~\bibnamefont {Manceau}}, \bibinfo {author} {\bibfnamefont {G.}~\bibnamefont {Leuchs}}, \bibinfo {author} {\bibfnamefont {F.}~\bibnamefont {Khalili}},\ and\ \bibinfo {author} {\bibfnamefont {M.}~\bibnamefont {Chekhova}},\ }\bibfield  {title} {\bibinfo {title} {{Detection Loss Tolerant Supersensitive Phase Measurement with an SU(1,1) Interferometer}},\ }\href {https://doi.org/10.1103/PhysRevLett.119.223604} {\bibfield  {journal} {\bibinfo  {journal} {Phys. Rev. Lett.}\ }\textbf {\bibinfo {volume} {119}},\ \bibinfo {pages} {223604} (\bibinfo {year} {2017})}\BibitemShut {NoStop}%
\bibitem [{\citenamefont {Miwa}\ \emph {et~al.}(2009)\citenamefont {Miwa}, \citenamefont {Yoshikawa}, \citenamefont {van Loock},\ and\ \citenamefont {Furusawa}}]{Miwa2009}%
  \BibitemOpen
  \bibfield  {author} {\bibinfo {author} {\bibfnamefont {Y.}~\bibnamefont {Miwa}}, \bibinfo {author} {\bibfnamefont {J.-i.}\ \bibnamefont {Yoshikawa}}, \bibinfo {author} {\bibfnamefont {P.}~\bibnamefont {van Loock}},\ and\ \bibinfo {author} {\bibfnamefont {A.}~\bibnamefont {Furusawa}},\ }\bibfield  {title} {\bibinfo {title} {{Demonstration of a universal one-way quantum quadratic phase gate}},\ }\href {https://doi.org/10.1103/PhysRevA.80.050303} {\bibfield  {journal} {\bibinfo  {journal} {Phys. Rev. A}\ }\textbf {\bibinfo {volume} {80}},\ \bibinfo {pages} {050303} (\bibinfo {year} {2009})}\BibitemShut {NoStop}%
\bibitem [{\citenamefont {Rasputnyi}\ \emph {et~al.}(2026)\citenamefont {Rasputnyi}, \citenamefont {Karuseichyk}, \citenamefont {Leuchs}, \citenamefont {Tani}, \citenamefont {Seletskiy},\ and\ \citenamefont {Chekhova}}]{Rasputnyi2026}%
  \BibitemOpen
  \bibfield  {author} {\bibinfo {author} {\bibfnamefont {A.}~\bibnamefont {Rasputnyi}}, \bibinfo {author} {\bibfnamefont {I.}~\bibnamefont {Karuseichyk}}, \bibinfo {author} {\bibfnamefont {G.}~\bibnamefont {Leuchs}}, \bibinfo {author} {\bibfnamefont {F.}~\bibnamefont {Tani}}, \bibinfo {author} {\bibfnamefont {D.}~\bibnamefont {Seletskiy}},\ and\ \bibinfo {author} {\bibfnamefont {M.}~\bibnamefont {Chekhova}},\ }\bibfield  {title} {\bibinfo {title} {{Kerr-induced non-Gaussianity of a bright ultrafast quantum state}},\ }\href {https://doi.org/10.1364/OPTICA.599324} {\bibfield  {journal} {\bibinfo  {journal} {Optica}\ }\textbf {\bibinfo {volume} {13}},\ \bibinfo {pages} {1232} (\bibinfo {year} {2026})}\BibitemShut {NoStop}%
\bibitem [{\citenamefont {Beno}\ \emph {et~al.}(1987)\citenamefont {Beno}, \citenamefont {Soderholm}, \citenamefont {Capone}, \citenamefont {Hinks}, \citenamefont {Jorgensen}, \citenamefont {Grace}, \citenamefont {Schuller}, \citenamefont {Segre},\ and\ \citenamefont {Zhang}}]{Beno1987}%
  \BibitemOpen
  \bibfield  {author} {\bibinfo {author} {\bibfnamefont {M.~A.}\ \bibnamefont {Beno}}, \bibinfo {author} {\bibfnamefont {L.}~\bibnamefont {Soderholm}}, \bibinfo {author} {\bibfnamefont {D.~W.}\ \bibnamefont {Capone}}, \bibinfo {author} {\bibfnamefont {D.~G.}\ \bibnamefont {Hinks}}, \bibinfo {author} {\bibfnamefont {J.~D.}\ \bibnamefont {Jorgensen}}, \bibinfo {author} {\bibfnamefont {J.~D.}\ \bibnamefont {Grace}}, \bibinfo {author} {\bibfnamefont {I.~K.}\ \bibnamefont {Schuller}}, \bibinfo {author} {\bibfnamefont {C.~U.}\ \bibnamefont {Segre}},\ and\ \bibinfo {author} {\bibfnamefont {K.}~\bibnamefont {Zhang}},\ }\bibfield  {title} {\bibinfo {title} {{Structure of the single-phase high-temperature superconductor YBa${}_2$Cu${}_3$O${}_{7-\delta}$}},\ }\href {https://doi.org/10.1063/1.98886} {\bibfield  {journal} {\bibinfo  {journal} {Appl. Phys. Lett.}\ }\textbf {\bibinfo {volume} {51}},\ \bibinfo {pages} {57} (\bibinfo {year} {1987})}\BibitemShut {NoStop}%
\bibitem [{\citenamefont {Rosenberg}\ \emph {et~al.}(1990)\citenamefont {Rosenberg}, \citenamefont {Barker}, \citenamefont {Noh}, \citenamefont {Ohsaka},\ and\ \citenamefont {Sievers}}]{Rosenberg1990}%
  \BibitemOpen
  \bibfield  {author} {\bibinfo {author} {\bibfnamefont {A.}~\bibnamefont {Rosenberg}}, \bibinfo {author} {\bibfnamefont {A.~S.}\ \bibnamefont {Barker}}, \bibinfo {author} {\bibfnamefont {T.~W.}\ \bibnamefont {Noh}}, \bibinfo {author} {\bibfnamefont {T.}~\bibnamefont {Ohsaka}},\ and\ \bibinfo {author} {\bibfnamefont {A.~J.}\ \bibnamefont {Sievers}},\ }\bibfield  {title} {\bibinfo {title} {{Infrared diffuse reflectivity study of high-${\mathit{T}}_{\mathit{c}}$ superconductors}},\ }\href {https://doi.org/10.1103/PhysRevB.41.7213} {\bibfield  {journal} {\bibinfo  {journal} {Phys. Rev. B}\ }\textbf {\bibinfo {volume} {41}},\ \bibinfo {pages} {7213} (\bibinfo {year} {1990})}\BibitemShut {NoStop}%
\bibitem [{\citenamefont {Umenne}\ and\ \citenamefont {Srinivasu}(2017)}]{Umenne2017}%
  \BibitemOpen
  \bibfield  {author} {\bibinfo {author} {\bibfnamefont {P.}~\bibnamefont {Umenne}}\ and\ \bibinfo {author} {\bibfnamefont {V.~V.}\ \bibnamefont {Srinivasu}},\ }\bibfield  {title} {\bibinfo {title} {{Femtosecond-laser fabrication of micron and sub-micron sized S-shaped constrictions on high $T_c$ superconducting YBa${}_2$Cu${}_3$O${}_{7-x}$ thin films: ablation and lithography issues}},\ }\href {https://doi.org/10.1007/s10854-016-6253-z} {\bibfield  {journal} {\bibinfo  {journal} {J. Mater. Sci. Mater. Electron.}\ }\textbf {\bibinfo {volume} {28}},\ \bibinfo {pages} {5817} (\bibinfo {year} {2017})}\BibitemShut {NoStop}%
\bibitem [{\citenamefont {Zurek}(2003)}]{Zurek2003}%
  \BibitemOpen
  \bibfield  {author} {\bibinfo {author} {\bibfnamefont {W.~H.}\ \bibnamefont {Zurek}},\ }\bibfield  {title} {\bibinfo {title} {{Decoherence, einselection, and the quantum origins of the classical}},\ }\href {https://doi.org/10.1103/RevModPhys.75.715} {\bibfield  {journal} {\bibinfo  {journal} {Rev. Mod. Phys.}\ }\textbf {\bibinfo {volume} {75}},\ \bibinfo {pages} {715} (\bibinfo {year} {2003})}\BibitemShut {NoStop}%
\bibitem [{\citenamefont {Bardeen}\ \emph {et~al.}(1957)\citenamefont {Bardeen}, \citenamefont {Cooper},\ and\ \citenamefont {Schrieffer}}]{Bardeen1957}%
  \BibitemOpen
  \bibfield  {author} {\bibinfo {author} {\bibfnamefont {J.}~\bibnamefont {Bardeen}}, \bibinfo {author} {\bibfnamefont {L.~N.}\ \bibnamefont {Cooper}},\ and\ \bibinfo {author} {\bibfnamefont {J.~R.}\ \bibnamefont {Schrieffer}},\ }\bibfield  {title} {\bibinfo {title} {{Theory of Superconductivity}},\ }\href {https://doi.org/10.1103/PhysRev.108.1175} {\bibfield  {journal} {\bibinfo  {journal} {Phys. Rev.}\ }\textbf {\bibinfo {volume} {108}},\ \bibinfo {pages} {1175} (\bibinfo {year} {1957})}\BibitemShut {NoStop}%
\bibitem [{\citenamefont {Imai}(2026{\natexlab{b}})}]{Imai2026}%
  \BibitemOpen
  \bibfield  {author} {\bibinfo {author} {\bibfnamefont {S.}~\bibnamefont {Imai}},\ }\bibfield  {title} {\bibinfo {title} {{Macroscopic Schr{\"{o}}dinger-cat states of nonequilibrium electrons induced by cat-state optical driving and projective measurements on the light field}},\ }\href {https://doi.org/10.1103/kzr9-fxx3} {\bibfield  {journal} {\bibinfo  {journal} {Phys. Rev. A}\ }\textbf {\bibinfo {volume} {113}},\ \bibinfo {pages} {023702} (\bibinfo {year} {2026}{\natexlab{b}})}\BibitemShut {NoStop}%
\bibitem [{\citenamefont {Imai}\ \emph {et~al.}(2026)\citenamefont {Imai}, \citenamefont {Ono},\ and\ \citenamefont {Tsuji}}]{Imai2026b}%
  \BibitemOpen
  \bibfield  {author} {\bibinfo {author} {\bibfnamefont {S.}~\bibnamefont {Imai}}, \bibinfo {author} {\bibfnamefont {A.}~\bibnamefont {Ono}},\ and\ \bibinfo {author} {\bibfnamefont {N.}~\bibnamefont {Tsuji}},\ }\bibfield  {title} {\bibinfo {title} {{Electron dynamics induced by quantum cat-state light}},\ }\href {https://doi.org/10.1103/7vll-vh3l} {\bibfield  {journal} {\bibinfo  {journal} {Phys. Rev. A}\ }\textbf {\bibinfo {volume} {114}},\ \bibinfo {pages} {L011102} (\bibinfo {year} {2026})}\BibitemShut {NoStop}%
\bibitem [{\citenamefont {Janszky}\ and\ \citenamefont {Vinogradov}(1990)}]{Janszky1990}%
  \BibitemOpen
  \bibfield  {author} {\bibinfo {author} {\bibfnamefont {J.}~\bibnamefont {Janszky}}\ and\ \bibinfo {author} {\bibfnamefont {A.~V.}\ \bibnamefont {Vinogradov}},\ }\bibfield  {title} {\bibinfo {title} {{Squeezing via one-dimensional distribution of coherent states}},\ }\href {https://doi.org/10.1103/PhysRevLett.64.2771} {\bibfield  {journal} {\bibinfo  {journal} {Phys. Rev. Lett.}\ }\textbf {\bibinfo {volume} {64}},\ \bibinfo {pages} {2771} (\bibinfo {year} {1990})}\BibitemShut {NoStop}%
\bibitem [{\citenamefont {Bhatnagar}\ \emph {et~al.}(1954)\citenamefont {Bhatnagar}, \citenamefont {Gross},\ and\ \citenamefont {Krook}}]{Bhatnagar1954}%
  \BibitemOpen
  \bibfield  {author} {\bibinfo {author} {\bibfnamefont {P.~L.}\ \bibnamefont {Bhatnagar}}, \bibinfo {author} {\bibfnamefont {E.~P.}\ \bibnamefont {Gross}},\ and\ \bibinfo {author} {\bibfnamefont {M.}~\bibnamefont {Krook}},\ }\bibfield  {title} {\bibinfo {title} {{A Model for Collision Processes in Gases. I. Small Amplitude Processes in Charged and Neutral One-Component Systems}},\ }\href {https://doi.org/10.1103/PhysRev.94.511} {\bibfield  {journal} {\bibinfo  {journal} {Phys. Rev.}\ }\textbf {\bibinfo {volume} {94}},\ \bibinfo {pages} {511} (\bibinfo {year} {1954})}\BibitemShut {NoStop}%
\bibitem [{\citenamefont {Anderson}(1958)}]{Anderson1958a}%
  \BibitemOpen
  \bibfield  {author} {\bibinfo {author} {\bibfnamefont {P.~W.}\ \bibnamefont {Anderson}},\ }\bibfield  {title} {\bibinfo {title} {{Random-Phase Approximation in the Theory of Superconductivity}},\ }\href {https://doi.org/10.1103/PhysRev.112.1900} {\bibfield  {journal} {\bibinfo  {journal} {Phys. Rev.}\ }\textbf {\bibinfo {volume} {112}},\ \bibinfo {pages} {1900} (\bibinfo {year} {1958})}\BibitemShut {NoStop}%
\bibitem [{\citenamefont {Audenaert}\ \emph {et~al.}(2008)\citenamefont {Audenaert}, \citenamefont {Nussbaum}, \citenamefont {Szko{\l}a},\ and\ \citenamefont {Verstraete}}]{Audenaert2008}%
  \BibitemOpen
  \bibfield  {author} {\bibinfo {author} {\bibfnamefont {K.~M.~R.}\ \bibnamefont {Audenaert}}, \bibinfo {author} {\bibfnamefont {M.}~\bibnamefont {Nussbaum}}, \bibinfo {author} {\bibfnamefont {A.}~\bibnamefont {Szko{\l}a}},\ and\ \bibinfo {author} {\bibfnamefont {F.}~\bibnamefont {Verstraete}},\ }\bibfield  {title} {\bibinfo {title} {{Asymptotic Error Rates in Quantum Hypothesis Testing}},\ }\href {https://doi.org/10.1007/s00220-008-0417-5} {\bibfield  {journal} {\bibinfo  {journal} {Commun. Math. Phys.}\ }\textbf {\bibinfo {volume} {279}},\ \bibinfo {pages} {251} (\bibinfo {year} {2008})}\BibitemShut {NoStop}%
\bibitem [{\citenamefont {Jen{\v{c}}ov{\'{a}}}(2010)}]{Jencova2010}%
  \BibitemOpen
  \bibfield  {author} {\bibinfo {author} {\bibfnamefont {A.}~\bibnamefont {Jen{\v{c}}ov{\'{a}}}},\ }\bibfield  {title} {\bibinfo {title} {{Quantum Hypothesis Testing and Sufficient Subalgebras}},\ }\href {https://doi.org/10.1007/s11005-010-0398-0} {\bibfield  {journal} {\bibinfo  {journal} {Lett. Math. Phys.}\ }\textbf {\bibinfo {volume} {93}},\ \bibinfo {pages} {15} (\bibinfo {year} {2010})}\BibitemShut {NoStop}%
\bibitem [{\citenamefont {Holstein}\ and\ \citenamefont {Primakoff}(1940)}]{Holstein1940}%
  \BibitemOpen
  \bibfield  {author} {\bibinfo {author} {\bibfnamefont {T.}~\bibnamefont {Holstein}}\ and\ \bibinfo {author} {\bibfnamefont {H.}~\bibnamefont {Primakoff}},\ }\bibfield  {title} {\bibinfo {title} {{Field Dependence of the Intrinsic Domain Magnetization of a Ferromagnet}},\ }\href {https://doi.org/10.1103/PhysRev.58.1098} {\bibfield  {journal} {\bibinfo  {journal} {Phys. Rev.}\ }\textbf {\bibinfo {volume} {58}},\ \bibinfo {pages} {1098} (\bibinfo {year} {1940})}\BibitemShut {NoStop}%
\bibitem [{\citenamefont {Lyu}\ \emph {et~al.}(2020)\citenamefont {Lyu}, \citenamefont {Lv},\ and\ \citenamefont {Zhou}}]{Lyu2020b}%
  \BibitemOpen
  \bibfield  {author} {\bibinfo {author} {\bibfnamefont {C.}~\bibnamefont {Lyu}}, \bibinfo {author} {\bibfnamefont {C.}~\bibnamefont {Lv}},\ and\ \bibinfo {author} {\bibfnamefont {Q.}~\bibnamefont {Zhou}},\ }\bibfield  {title} {\bibinfo {title} {{Geometrizing Quantum Dynamics of a Bose-Einstein Condensate}},\ }\href {https://doi.org/10.1103/PhysRevLett.125.253401} {\bibfield  {journal} {\bibinfo  {journal} {Phys. Rev. Lett.}\ }\textbf {\bibinfo {volume} {125}},\ \bibinfo {pages} {253401} (\bibinfo {year} {2020})}\BibitemShut {NoStop}%
\end{thebibliography}%

\section*{Acknowledgments}
We thank A. Ono for fruitful discussions.

\section*{Funding statement}
S.I. was supported by JSPS KAKENHI Grant Numbers JP25K17343 and JP26K21749. K.T. was supported by JSPS KAKENHI Grant Numbers JP25K17312, JP26H00385 and JP26H00382, as well as by JST PRESTO, Japan (Grant Number JPMJPR2596), and JST CREST, Japan (Grant Number JPMJCR26C1).

\section*{Author contributions}
S.I. conceived the study and further developed the initial idea through discussions with K.T. S.I. developed the theoretical framework and performed the analytical and numerical calculations. Both authors interpreted the results and discussed their physical implications. S.I. wrote the first draft of the manuscript, and both authors revised it.

\section*{Competing interests}
The authors declare no competing interests.

\section*{Extended Data}

\begin{figure}[htbp]
\centering
\includegraphics[width=0.75\linewidth]{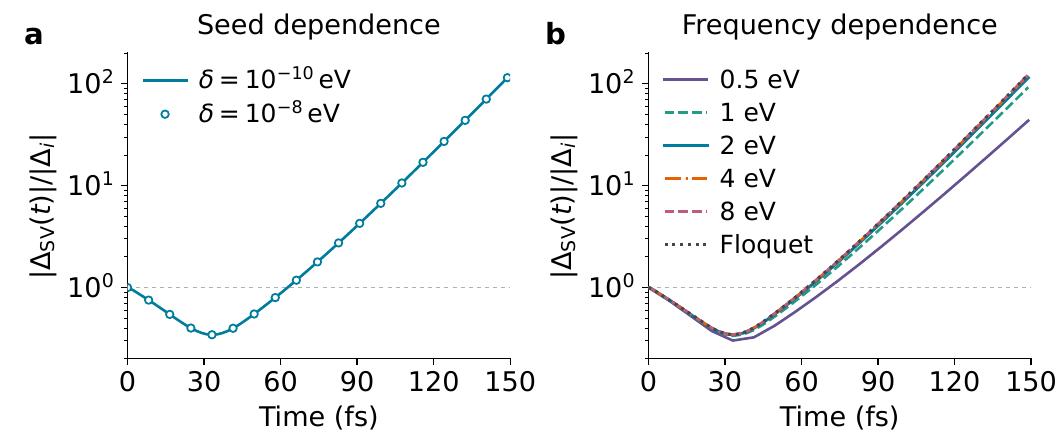}
\extendedlegend{ed:1}{%
\textbf{Seed and frequency dependence of the pair-amplitude gain under SV driving.}
\textbf{a,} Initial total pair fields of $\delta=10^{-10}$~eV (solid blue line, as in Fig.~\ref{fig:1}c) and a $100$-fold larger value of $10^{-8}$~eV (open circles).
The gains agree well when normalized to the respective initial internal pair fields $|\Delta_i|$.
\textbf{b,} Photon energies $\hbar\omega$ of 0.5, 1, 2, 4 and 8~eV.
The $2$~eV case is that of Fig.~\ref{fig:1}c.
The black dotted line shows the Floquet quench result.
As the drive frequency increases, the time evolution of the gain approaches the high-frequency limit.
}
\end{figure}

\Needspace{17\baselineskip}
\begin{figure}[htbp]
\centering
\includegraphics[width=0.595\linewidth]{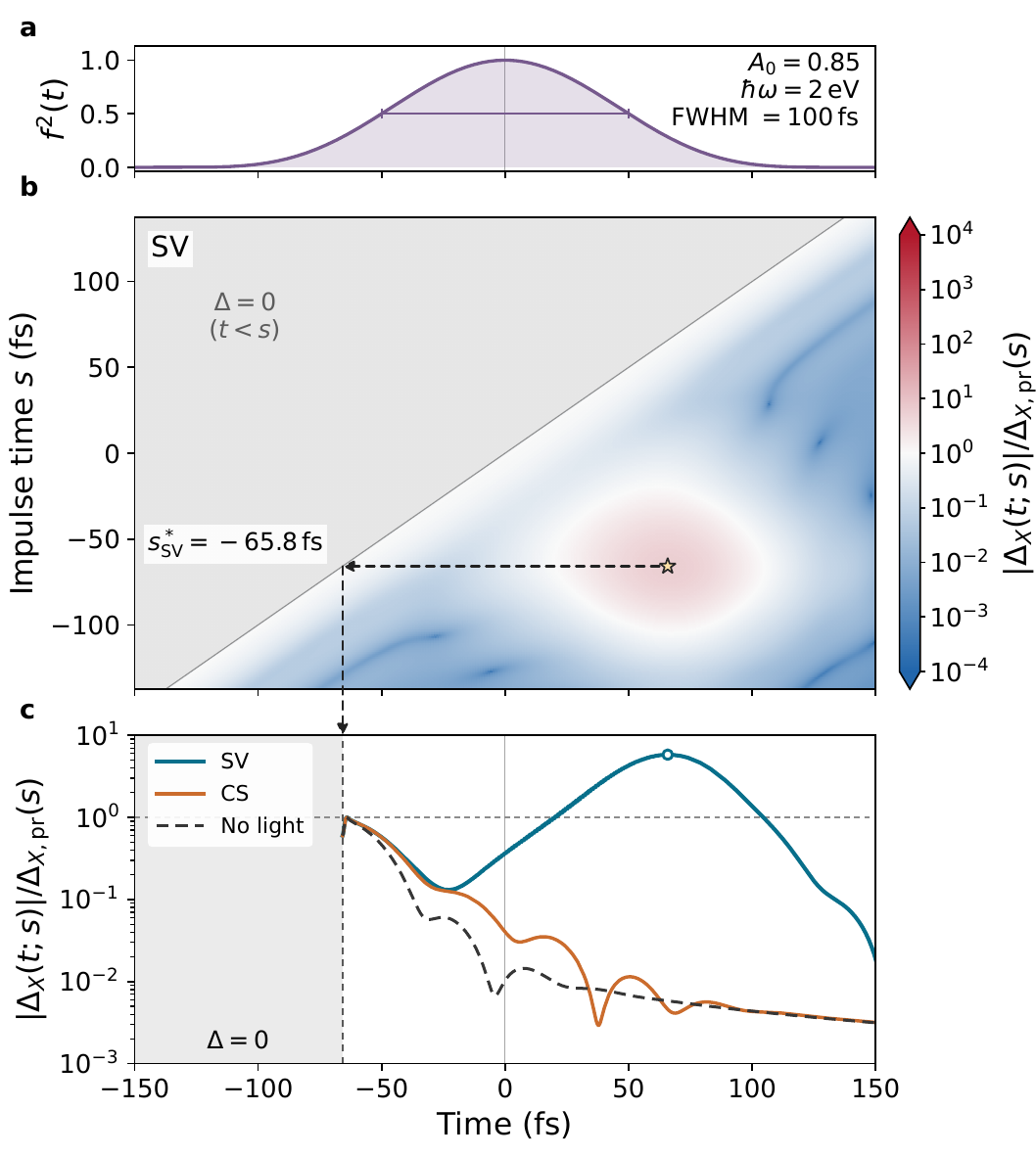}
\extendedlegend{ed:2}{%
\textbf{Dependence of the pair-amplitude gain on the impulse time of a weak pair source under pulsed driving.}
\textbf{a,} Normalized pulse intensity envelope $f^2(t)$ for $A_0=0.85$ and $\hbar\omega=2$~eV.
The horizontal bar indicates the full width at half maximum of 100~fs.
\textbf{b,} Pair-amplitude gain under SV driving as a function of observation time $t$ and impulse time $s$ of the weak pair source.
Gray indicates $t<s$.
The star marks $(s,t)=(-65.8,65.8)$~fs, where the pair amplitude $|\Delta_{\mathrm{SV}}(t;s)|$  reaches its maximum in the second half of the pulse.
\textbf{c,} Time evolution of the pair-amplitude gain for SV, a CS and no light, all with the same impulse time $s_{\mathrm{SV}}^*$.
The open circle corresponds to the star in \textbf{b}.
}
\end{figure}

\end{document}